\documentclass[a4paper,twocolumn,10pt]{quantumarticle}
\pdfoutput=1
\usepackage[utf8]{inputenc}
\usepackage[T1]{fontenc}
\usepackage[numbers,sort&compress]{natbib}
\usepackage{amsmath,amssymb,amsthm,mathtools,graphicx,booktabs,xcolor}
\usepackage[strings]{underscore}
\usepackage{hyperref}
\newtheorem{theorem}{Theorem}
\newtheorem{proposition}[theorem]{Proposition}
\newtheorem{lemma}[theorem]{Lemma}
\newtheorem{corollary}[theorem]{Corollary}
\theoremstyle{definition}
\newtheorem{definition}[theorem]{Definition}
\DeclareMathOperator{\Tr}{Tr}
\DeclareMathOperator{\KL}{KL}
\DeclareMathOperator{\TV}{TV}
\DeclareMathOperator{\spn}{span}
\newcommand{\cE}{\mathcal E}
\newcommand{\cD}{\mathcal D_{++}}
\newcommand{\cH}{\mathcal H_0}
\newcommand{\act}{\mathsf m}
\newcommand{\RR}{\mathfrak R}
\newcommand{\E}{\mathbb E}
\newcommand{\ket}[1]{|#1\rangle}
\newcommand{\bra}[1]{\langle#1|}
\newcommand{\ketbra}[1]{|#1\rangle\langle#1|}
\newcommand{\norm}[1]{\lVert#1\rVert}
\newcommand{\nQubitExpThreeZ}{0.510}
\newcommand{\nQubitRatioThreeZ}{0.961}
\newcommand{\nQubitErrThreeZ}{0.025}
\newcommand{\nQubitExpThreeT}{0.508}
\newcommand{\nQubitRatioThreeT}{0.958}
\newcommand{\nQubitErrThreeT}{0.025}
\newcommand{\nQubitExpSixZ}{0.518}
\newcommand{\nQubitRatioSixZ}{0.953}
\newcommand{\nQubitErrSixZ}{0.024}
\newcommand{\nQubitExpSixT}{0.519}
\newcommand{\nQubitRatioSixT}{0.938}
\newcommand{\nQubitErrSixT}{0.024}
\newcommand{\nQubitExpNineZ}{0.532}
\newcommand{\nQubitRatioNineZ}{0.882}
\newcommand{\nQubitErrNineZ}{0.021}
\newcommand{\nQubitExpNineT}{0.539}
\newcommand{\nQubitRatioNineT}{0.859}
\newcommand{\nQubitErrNineT}{0.025}
\newcommand{\nEntExpSix}{0.500}
\newcommand{\nEntRatioSix}{0.994}
\newcommand{\nEntErrSix}{0.025}
\newcommand{\nEntExpSevenFive}{0.499}
\newcommand{\nEntRatioSevenFive}{0.988}
\newcommand{\nEntErrSevenFive}{0.025}
\newcommand{\nEntExpNine}{0.500}
\newcommand{\nEntRatioNine}{1.010}
\newcommand{\nEntErrNine}{0.025}
\newcommand{\nLogSlopeSixFive}{0.503}
\newcommand{\nLogSlopeEight}{0.504}
\newcommand{\nLogSlopeNineFive}{0.506}
\newcommand{\nDirRatioThousand}{101}
\newcommand{\nDirRatioHundredThousand}{854}
\newcommand{\nNetIdeal}{368.1}
\newcommand{\nNetKnown}{364.5}
\newcommand{\nNetBest}{241.5}
\newcommand{\nNetOne}{10.6}
\newcommand{\nNetErr}{4.5}
\newcommand{\nNetBestPct}{96}
\newcommand{\nNetOnePct}{86}
\newcommand{\nDirRatioThousandMain}{105}
\newcommand{\nDirRatioHundredThousandMain}{904}
\newcommand{\nNetOneMain}{-1.1}
\newcommand{\nNetErrMain}{4.8}
\newcommand{\nNetExact}{3.4}
\newcommand{\nFluct}{0.66}
\newcommand{\nLeadBest}{5.0}
\newcommand{\nLeadSd}{7.6}
\newcommand{\nBreakNine}{190}
\newcommand{\nBreakSevenFive}{340}
\newcommand{\nBreakSix}{1{,}200}
\newcommand{\nCircThree}{0.137}
\newcommand{\nCircUpThree}{0.295}
\newcommand{\nCircRatioThree}{2.2}
\newcommand{\nCircSix}{0.168}
\newcommand{\nCircUpSix}{0.555}
\newcommand{\nCircRatioSix}{3.3}
\newcommand{\nCircNine}{0.106}
\newcommand{\nCircUpNine}{0.642}
\newcommand{\nCircRatioNine}{6.1}
\newcommand{\nLocSix}{0.52}
\newcommand{\nLocSevenFive}{0.54}
\newcommand{\nLocNine}{0.56}
\newcommand{\nExpErr}{0.009}
\newcommand{\nAlarmMixedFive}{858}
\newcommand{\nAlarmMixedOne}{141}
\newcommand{\nAlarmSepFive}{727}
\newcommand{\nAlarmSepOne}{176}
\newcommand{\nDeciding}{16}
\newcommand{\nDecidingOk}{14}
\newcommand{\nTraj}{2{,}000}
\newcommand{\nAlarmTraj}{20{,}000}
\newcommand{\nAlarmRounds}{2{,}000}

\begin{document}
\title{The price of learning how to measure in sequential quantum tests}
\author{Zhiyi Shao}
\affiliation{Department of Physics, University of Michigan, Ann Arbor, Michigan 48109, USA}
\date{December 26, 2026}
\begin{abstract}
Sequential quantum tests can accumulate evidence by betting on measurement outcomes.
The best bet depends on the unknown state, so the experimenter may have to learn how to measure from the copies being tested.
We study the resulting loss of expected log-wealth after $n$ single-copy measurements, over convex compact sets of full-rank candidate states with nonempty interior.
For tests of separability the minimax and the minimum average loss are of order $\sqrt n$ whenever the set contains an entangled state: at every full-rank entangled state, the optimal measurement cannot distinguish some nearby states that require different bets.
We prove that such hidden directions exist on every connected open region on which the eigenprojections of the optimal bet vary while their number stays constant.
For tests of the fidelity with a pure target state only the odds have to be learned, and the minimax loss is at most of order $\log n$.
The optimal rates remain the same if we allow all nonnegative statistics whose expectation is at most one for independent copies of each null state.
For tests at level $\alpha$ that stop only to reject, and candidates separated from the null set, the minimax expected number of additional copies is of order $\sqrt{\log(1/\alpha)}$ and $\log\log(1/\alpha)$, respectively.

\end{abstract}
\maketitle
\section{Introduction}

Suppose a source is claimed to emit separable pairs of qubits.
Choose a projector $P$ onto a maximally entangled state and measure $\{P,I-P\}$ on each pair.
Every separable state gives the first outcome with probability at most $1/2$.
For any $q$ with $1/2<q\le1$, multiplying our wealth by $2q$ on the first outcome and by $2(1-q)$ on the second therefore cannot increase its expectation if the claim is true.
Starting from unit wealth, we may reject separability as soon as the wealth reaches $1/\alpha$, with probability at most $\alpha$ of doing so wrongly.
The guarantee holds at any stopping time and for sources that change from pair to pair, even depending on the past, as long as each conditional state is separable.
This is testing by betting, and the wealth is an example of an e-process~\cite{ramdas2022safe,ramdas2024evalues,ramdas2020admissible}.

If the source in fact emits independent copies of an entangled state, the choice of $P$ matters.
If $p=\Tr\rho P>1/2$, choosing $q=p$ gives a positive expected logarithmic growth. Another projector or other payoffs may give no growth, and some entangled states require a different measurement altogether.
For a known state one maximizes the expected logarithm of the wealth, as proposed by Kelly~\cite{kelly1956new}.
For an unknown state the experimenter may have to learn a good measurement from the same copies that are used for the test.
How much evidence must be sacrificed for that?

For tests of separability the unavoidable cost is of order $\sqrt n$ after $n$ copies, even if arbitrary measurements on each pair are allowed.
For tests of the fidelity with a known pure target state it is of order $\log n$.
Both statements refer to the worst case over a convex compact set of full-rank candidate states that has nonempty interior and is not contained in the null hypothesis.

What separates the two cases is whether the optimal measurement can detect those changes of the state that would call for another bet.
Our main structural result is that it often cannot. Consider a connected open region of full-rank states on which the optimal bet has a constant number of distinct eigenvalues. If one of its eigenprojections varies, then somewhere in this region there is a change of the state that alters the optimal bet to first order but leaves the outcome distribution of the optimal measurement unchanged.
We now illustrate this mechanism, and then state the results.

\begin{figure*}[t]
\includegraphics{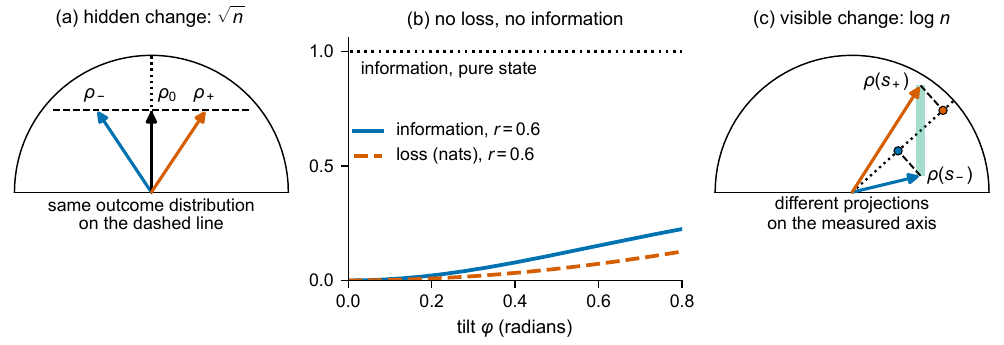}
\caption{When learning the measurement is expensive, for a qubit tested against $S=\{I/2\}$. The half-discs in (a) and (c) are sections through the Bloch ball. (a) The dotted line is the measurement axis that is optimal at $\rho_0$. All states on the dashed line have the same outcome distribution under this measurement, but their optimal axes differ. The square-root lower bound uses neighbours of $\rho_0$ at a distance of order $n^{-1/4}$. (b) For $r=0.6$ both the Fisher information about a rotation of the Bloch vector and the loss of expected log-wealth with payoffs $1\pm r$ vanish quadratically as the tilt of the measurement goes to zero. For a pure state the information stays at one for every nonzero tilt. (c) On the family of Proposition~\ref{prop:visible}, drawn as a green segment, the optimal axis also varies, but the outcome distribution under the measurement that is optimal at the central state changes to first order, and the minimax regret is logarithmic.}
\label{fig:mech}
\end{figure*}

\emph{One qubit.}
Suppose the claim is that the source emits the maximally mixed state, while it emits a state whose Bloch vector has known length $0<r<1$ and unknown direction in a known plane.
The best bet measures along the Bloch vector.
If the measurement is tilted by an angle $\varphi$, the outcome probabilities are $(1\pm r\cos\varphi)/2$, and their first derivatives vanish at $\varphi=0$: a measurement that is almost right does not reveal in which direction it should be corrected (Fig.~\ref{fig:mech}).

One way to gain information is to tilt the measurement on purpose. A small tilt $\varepsilon$ in this plane, with payoffs $1\pm r$, costs evidence of order $\varepsilon^2$ per copy and yields Fisher information of order $\varepsilon^2$ about the angle (Sec.~\ref{sec:setting}).
Heuristically, $n$ copies then determine the angle with squared error of order $1/(n\varepsilon^2)$, which costs $1/\varepsilon^2$ over $n$ copies.
Balancing this against the cost $n\varepsilon^2$ of the tilt gives a total of order $\sqrt n$, at $\varepsilon^2\sim n^{-1/2}$.

If a common optimal measurement is known, only the odds have to be learned. A related classical result is Cover's logarithmic upper bound on the loss of log-wealth relative to the best constant rebalanced portfolio, for a fixed number of assets~\cite{cover1991universal}.

\emph{What is new.}
Perturbations that are invisible to the optimal decision but change it are a known source of square-root regret. In adaptive control they are the basis of a classification of learning rates~\cite{liu2026controller}, and for depolarized states on a known orbit a trade-off between information and loss is known~\cite{yuan2026decoherence}.
There the condition is evaluated for a given model.
Here the optimal bet is defined implicitly, by a convex optimization whose constraints come from the null states, and we prove that such perturbations must exist on every connected open region of the kind described above (Proposition~\ref{prop:rigid}). The reason is that the logarithm of the optimal bet represents the derivative of a convex function, whose Hessian exists and is symmetric almost everywhere.

For separability, invariance under local unitaries supplies such a perturbation explicitly at every full-rank entangled state, without any assumption on the spectrum (Corollary~\ref{cor:sym}).
The resulting lower bounds are not an artefact of betting. They hold for arbitrary statistics that are valid only at the final time and only for independent copies of each fixed null state (Theorem~\ref{thm:iidevidence}).
Section~\ref{sec:related} gives a detailed comparison with earlier work.

\emph{Results.}
Let $S$ be a convex compact set of null states that contains a full-rank state, and let the source emit independent copies of an unknown full-rank state $\rho$, measured adaptively one at a time.

The figure of merit is the regret: the expected log-wealth lost relative to an experimenter who knows $\rho$ and always plays the optimal bet $E^*(\rho)$, a positive operator whose eigenprojections say what to measure and whose eigenvalues are the payoffs.
Learning does not change the optimal growth rate, but it can consume a substantial part of the evidence available after finitely many copies.
Suppose the experimenter knows only that $\rho$ lies in a convex compact set $K$ of full-rank states with nonempty interior and $K\not\subset S$.
\begin{itemize}
\item \emph{General rule} (Theorem~\ref{thm:class}). If the optimal bets of the candidate states commute, one measurement is optimal for all of them and the minimax regret is of order $\log n$. If some eigenprojection of $E^*$ varies on a connected open subset of $K$ on which the number of distinct eigenvalues of $E^*$ is constant, it is of order $\sqrt n$. These two cases are exhaustive if that number is constant in the whole interior of $K$; what remains open otherwise is described in Sec.~\ref{sec:disc}.
\item \emph{Separability} (Corollary~\ref{cor:sym}). The minimax and the minimum average regret over $K$ are of order $\sqrt n$. The cost is not due to exceptional states: the minimax rate already holds within a distance of order $n^{-1/4}$ of every full-rank entangled state, and for every sequence of strategies almost every such state incurs regret of at least a positive, state-dependent multiple of $\sqrt n$ for infinitely many $n$. For a single full-rank null state the minimax and the minimum average regret are also of order $\sqrt n$ (Corollary~\ref{cor:simple}).
\item \emph{A constraint on one fixed projective measurement}, for example ``the fidelity with $P$ is at most $1/2$'' (Proposition~\ref{prop:coarse}). The minimax regret is of order $\log n$.
\item \emph{Additional copies} (Theorem~\ref{thm:stop}). In tests at significance level $\alpha$ that stop when the evidence suffices, and for $K$ disjoint from $S$, not knowing the state costs of order $\sqrt{\log(1/\alpha)}$ additional copies in the square-root case and of order $\log\log(1/\alpha)$ in the logarithmic case. The latter has classical precedents (Sec.~\ref{sec:related}).
\item \emph{Quantum memory} (Proposition~\ref{prop:memory}). For a maximally mixed null state the square-root cost persists if blocks of any fixed size are measured jointly and only classical information is kept between blocks, and becomes logarithmic if all copies can be measured jointly.
\item \emph{Constants} (Proposition~\ref{prop:circle}). For a Bloch vector on a known circle we give explicit lower and upper bounds on the leading coefficient.
\end{itemize}

\section{Betting against a set of states}
\label{sec:setting}

Let $S$ be a nonempty convex compact set of density matrices in finite dimension $d\ge2$ that contains a full-rank state $\sigma_0$, and let $B=1/\lambda_{\min}(\sigma_0)$.
Logarithms are natural, $\log0=-\infty$, and $\norm\cdot_2$ and $\norm\cdot_\infty$ are the Hilbert--Schmidt and operator norms.

\emph{Protocol.}
In round $t$ the experimenter receives one copy.
Before observing an outcome, the experimenter chooses a POVM with finitely many outcomes, $M_i\succeq0$, $M_i\ne0$, $\sum_iM_i=I$, together with payoffs $x_i\ge0$, and the wealth is multiplied by $x_i$ if outcome $i$ occurs.
The action $\act_t$ may depend on all earlier actions and outcomes and on private randomness.
It is legal if
\begin{equation}
E_{\act}:=\sum_i x_iM_i\in\cE,
\end{equation}
where $\cE=\{E\succeq0:\Tr\sigma E\le1\text{ for all }\sigma\in S\}$. All actions below are legal.
The initial wealth is $W_0=1$.

\emph{Null hypothesis.}
In every round the source emits some state $\sigma_t\in S$, which may depend arbitrarily on the history $H_{t-1}$ and on the current action.
Then
\begin{equation}
\label{eq:super}
\E[W_t\mid H_{t-1},\act_t]=W_{t-1}\Tr\sigma_tE_{\act_t}\le W_{t-1},
\end{equation}
so $W_t$ is a nonnegative supermartingale, and Ville's inequality gives $\Pr(\exists t:W_t\ge1/\alpha)\le\alpha$ for $0<\alpha<1$.

\emph{Alternative.}
The source emits independent copies of an unknown state $\rho$ in the set $\cD$ of full-rank states.

\emph{Growth and regret.}
By operator concavity of the logarithm, the expected log-payoff of an action is at most $\Tr\rho\log E_{\act}$, with equality if the eigenbasis of $E_{\act}$ is measured and the eigenvalues are paid.
The optimal growth rate is therefore
\begin{equation}
g(\rho)=\max_{E\in\cE}\Tr\rho\log E.
\label{eq:g}
\end{equation}
It equals $\min_{\sigma\in S}D_M(\rho\|\sigma)$, where the measured relative entropy $D_M(\rho\|\sigma)$ is the largest relative entropy between the outcome distributions of one measurement on $\rho$ and $\sigma$ (Appendix~\ref{app:bet}; compare Refs.~\cite{berta2015variational,brandao2013adversarial}; Ref.~\cite{huang2024semidefinite} gives semidefinite programs that approximate measured relative entropies to prescribed accuracy).
The maximizer $E^*(\rho)$ is unique and positive definite.

We call a measurement \emph{optimal} at $\rho$ if some legal payoffs give it the expected log-payoff $g(\rho)$. The measurement in the eigenbasis of $E^*(\rho)$ is optimal, but it is not the only one if $E^*(\rho)$ has degenerate eigenvalues.
We write $\ell_\rho(\act)\ge0$ for the difference between $g(\rho)$ and the expected log-payoff of $\act$, and
\begin{align}
R_n^\pi(\rho)&=\E_\rho\sum_{t\le n}\ell_\rho(\act_t)=n\,g(\rho)-\E_\rho\log W_n,\\
\RR_n(K)&=\inf_\pi\sup_{\rho\in K}R_n^\pi(\rho)
\end{align}
for the regret of a strategy $\pi$ and for the minimax regret over a nonempty set $K$.
At a fixed horizon the regret is the expected logarithmic evidence forgone relative to a single-copy experimenter who knows the state.

\emph{General evidence.}
Wealth is one way to report evidence. More generally, let $Z_n\ge0$ be any Borel function of the history of $n$ rounds, including the private randomness, that satisfies
\begin{equation}
\E_{\sigma^{\otimes n}}Z_n\le1\quad\text{for every fixed }\sigma\in S.
\label{eq:iidvalid}
\end{equation}
Here the measurements are still made on one copy at a time, as described above; only the statistic is arbitrary. The condition requires validity only at the final time and only for independent copies of a fixed null state. It holds for the wealth $W_n$.

The regret of a measurement strategy with such a statistic is $n\,g(\rho)-\E_\rho\log Z_n$, and $n\,g(\rho)$ is still the largest possible value of $\E_\rho\log Z_n$ (Appendix~\ref{app:eprocess}).
We first state the results for betting strategies. Theorem~\ref{thm:iidevidence} extends the classification and the square-root lower bounds to this class.

\emph{Example.}
For a qubit and $S=\{I/2\}$ let $\rho=(I+\mathbf r\cdot\boldsymbol\sigma)/2$ with $r=|\mathbf r|<1$.
Then $E^*(\rho)=2\rho$: for $r>0$ measure along $\mathbf r$ and pay $1\pm r$; for $r=0$ the optimal bet is $I$.
A measurement tilted by an angle $\varphi$ from $\mathbf r\ne0$ has Fisher information
\begin{equation}
I(\varphi)=\frac{r^2\sin^2\varphi}{1-r^2\cos^2\varphi}
\end{equation}
about a rotation of $\mathbf r$ in the plane of the tilt, and with payoffs $1\pm r$ it costs $r\operatorname{artanh}(r)(1-\cos\varphi)$. Both are of order $\varphi^2$ for $0<r<1$, as used in the introduction.
For pure states, $r=1$, the information does not vanish as $\varphi\to0$, and the argument breaks down.

\section{Classification of the learning cost}
\label{sec:results}

We regard $\cD$ as an open subset of the affine space of Hermitian matrices with unit trace; interiors, volumes $|K|$ and integrals $d\rho$ refer to this space.
For a compact set $K$ of positive volume let
\begin{equation}
\overline{\RR}_n(K)=\inf_\pi\frac1{|K|}\int_KR_n^\pi(\rho)\,d\rho
\end{equation}
be the minimum average regret.
The dimension $d$, the null set $S$ and the candidate set $K$ are fixed in all asymptotic statements. The constants in $\Theta_K$ may depend on them, in particular on the smallest eigenvalue of the states in $K$, but not on $n$ or, in lower bounds, on the strategy.

A connected open set $U\subset\cD$ is called \emph{regular} if the number of distinct eigenvalues of $E^*$ is constant on $U$.
The union of all regular sets is dense in $\cD$.
For $S=\{I/d\}$, for instance, $E^*(\rho)=d\rho$, and regular means that the number of distinct eigenvalues of $\rho$ is constant.

\begin{theorem}
\label{thm:class}
Let $K\subset\cD$ be compact with nonempty interior.
\begin{enumerate}
\item[(a)] If $K\subset S$, then $E^*=I$ on $K$ and $\RR_n(K)=0$.
\item[(b)] If $K$ is convex, $K\not\subset S$ and the operators $E^*(\rho)$, $\rho\in K$, commute with each other, then $\RR_n(K)=\Theta_K(\log n)$.
\item[(c)] If the interior of $K$ contains a regular set on which some eigenprojection of $E^*$ is not constant, then $\RR_n(K)=\Theta_K(\sqrt n)$ and $\overline{\RR}_n(K)=\Theta_K(\sqrt n)$.
\end{enumerate}
If $K$ is convex and its interior is regular, exactly one of the three cases applies, and (c) is equivalent to the existence of $\rho,\tau\in K$ with $[E^*(\rho),E^*(\tau)]\ne0$.
\end{theorem}

\begin{table*}[t]
\caption{Orders of the minimax cost of not knowing the state. Copies are measured one at a time except in the last two rows. The candidate sets $K$ are compact sets of full-rank states, and ``solid'' stands for convex with nonempty interior and not contained in $S$. In the rows with a star the minimum average cost has the same order. The additional copies refer to tests at level $\alpha$ that stop only to reject and to $K$ disjoint from $S$ (Theorem~\ref{thm:stop}); a dash marks cases that we have not studied.}
\label{tab:summary}
\footnotesize
\renewcommand{\arraystretch}{1.2}
\begin{tabular*}{\textwidth}{@{\extracolsep{\fill}}llccl@{}}
\toprule
null hypothesis & candidate set $K$ & lost evidence & additional copies & result \\
\midrule
general & solid, optimal bets commute & $\log n$ & $\log\log(1/\alpha)$ & Theorem~\ref{thm:class}(b) \\
bound on a pure-state fidelity & solid & $\log n$ & $\log\log(1/\alpha)$ & Proposition~\ref{prop:coarse} \\
general & solid, an eigenprojection varies$^{\,\dagger}$ & $\sqrt n$\rlap{$^{\,*}$} & $\sqrt{\log(1/\alpha)}$\rlap{$^{\,*}$} & Theorem~\ref{thm:class}(c) \\
one full-rank state & solid & $\sqrt n$\rlap{$^{\,*}$} & $\sqrt{\log(1/\alpha)}$\rlap{$^{\,*}$} & Corollary~\ref{cor:simple} \\
separability & solid & $\sqrt n$\rlap{$^{\,*}$} & $\sqrt{\log(1/\alpha)}$\rlap{$^{\,*}$} & Corollary~\ref{cor:sym} \\
\midrule
$I/2$ & segment of Proposition~\ref{prop:visible} & $\log n$ & -- & Proposition~\ref{prop:visible} \\
qubit set of Proposition~\ref{prop:wedge} & convex, meets both regions & $\log n$ & -- & Proposition~\ref{prop:wedge} \\
\midrule
$I/d$, fixed blocks measured jointly & solid & $\sqrt n$ & -- & Proposition~\ref{prop:memory}(i) \\
$I/d$, all copies measured jointly & solid & $\log n$ & -- & Proposition~\ref{prop:memory}(ii) \\
\bottomrule
\multicolumn{5}{@{}l}{$^{\dagger}$ on a connected open subset of $K$ on which the number of distinct eigenvalues of $E^*$ is constant}
\end{tabular*}
\end{table*}

Table~\ref{tab:summary} collects the rates in this paper.
In case (a) there is no alternative to detect: $E^*$ is constant on an open set of states only if this set lies in $S$ (Appendix~\ref{app:class}).
In case (b) a single projective measurement $\{P_\alpha\}$ is optimal for all candidate states, and the problem is classical.
In case (c) the measurement has to be learned.

The interior of $K$ is often not regular; for example, it is not if it contains both interior points of $S$ and states outside $S$, since $E^*=I$ only on $S$.
The result below for simple null hypotheses therefore uses (c) with a suitable regular subset, and for separability we give a separate argument that does not need regular sets.

More generally, for convex $K$ on which the optimal bets do not all commute, (c) applies if some regular set $U$ in the interior of $K$ satisfies $K\setminus S\subset\overline U$.
Indeed, if all eigenprojections were constant on $U$, the optimal bets would commute on $\overline U$ by continuity, and hence on $K$, because $E^*=I$ on $K\cap S$.
For convex $K$ with nonempty interior, the remaining open case is that the optimal bets do not all commute but their eigenprojections are constant on every regular subset of the interior.

\subsection{When is the cost logarithmic?}

\begin{proposition}
\label{prop:coarse}
Let $\{P_\alpha\}_{\alpha=1}^k$ be a projective measurement with $k\ge2$ nonzero projections, let $Q$ be a convex compact set of probability vectors, at least one of them with all entries positive, and let
\begin{equation}
S_Q=\{\sigma:(\Tr P_\alpha\sigma)_\alpha\in Q\}.
\end{equation}
For $\rho\in\cD$ let $p_\alpha=\Tr P_\alpha\rho$ and let $q^*$ be the minimizer of the relative entropy $D(p\|q)$ over $q\in Q$, which is unique and has positive entries. Then
\begin{equation}
E^*(\rho)=\sum_\alpha\frac{p_\alpha}{q^*_\alpha}P_\alpha .
\label{eq:coarse}
\end{equation}
Hence $\RR_n(K)=\Theta_K(\log n)$ for every convex compact $K\subset\cD$ with nonempty interior and $K\not\subset S_Q$.
\end{proposition}

The coherences between the $P_\alpha$ are thus useless even if $\rho$ has them, because the null hypothesis allows them.
An example is $S=\{\sigma:\Tr P\sigma\le f_0\}$ for a known projector $P\ne0,I$ and $0<f_0<1$; if $P$ has rank one, this is a test of the fidelity with a pure target state.

For an effect $F=\sum_\alpha f_\alpha P_\alpha$ and a threshold with $\Tr\rho F<\mu<\lambda_{\max}(F)$, Theorem 1 and Corollary 1 of Ref.~\cite{collapse2026} give the measured relative entropy to the half-space $\{\sigma:\Tr\sigma F\ge\mu\}$ and a saddle point consisting of the spectral measurement of $F$ and a least favourable state.
For full-rank $\rho$ this state is $D\log[E^*(\rho)](\rho)$, and our proof uses the same construction. The fidelity test above corresponds to $F=I-P$ and $\mu=1-f_0$ when $\Tr P\rho>f_0$.

Proposition~\ref{prop:coarse} extends the reduction to arbitrary convex compact constraints on the outcome distribution and adds the minimax rate. The formula for $E^*$ is a direct extension: if $p\notin Q$, first-order optimality places $Q$ in the supporting half-space $\sum_\alpha(p_\alpha/q^*_\alpha)q_\alpha\le1$, with equality at $q^*$, and the same half-space construction applies; if $p\in Q$, then $q^*=p$ and $E^*=I$. The logarithmic rate for a fixed measurement is classical in nature.

\subsection{Why the assumptions are needed}

Sets without interior can be easier, even if the optimal measurement rotates on them:

\begin{proposition}
\label{prop:visible}
Let $S=\{I/2\}$ and $K=\{\frac12(I+bX+sZ):s_-\le s\le s_+\}$ with $b>0$, $0<s_-<s_+$ and $b^2+s_+^2<1$. The optimal measurement axis, along $(b,0,s)$, varies on $K$, but $\RR_n(K)=\Theta(\log n)$.
\end{proposition}

Here the parameter that rotates the measurement also changes its outcome probabilities to first order.
Optimal bets that do not commute do not by themselves imply a square-root cost either:

\begin{proposition}
\label{prop:wedge}
Let $\mathbf n_1,\mathbf n_2$ be linearly independent unit vectors, $0<r_0<1$ and $1+\mathbf n_1\!\cdot\mathbf n_2<2r_0^2$, and let $S$ be the set of qubit states whose Bloch vectors satisfy $\mathbf n_1\!\cdot\mathbf r\le r_0$ and $\mathbf n_2\!\cdot\mathbf r\le r_0$.
For $\mathbf n_i\!\cdot\mathbf r>r_0$ the optimal bet is not $I$ and is measured along $\mathbf n_i$, so there are convex compact $K\subset\cD$ with nonempty interior on which the bets do not commute. Nevertheless $\RR_n(K)=O_K(\log n)$ for every compact $K\subset\cD$, and $\RR_n(K)=\Theta_K(\log n)$ if $K$ is convex and contains states from both regions.
\end{proposition}

The two regions $\mathbf n_i\!\cdot\mathbf r>r_0$ are separated by states of $S$, on which $E^*=I$ has a single eigenvalue.
On each region the measurement is constant, and the regions are separated well enough that $O(\log n)$ exploratory measurements suffice to select the correct axis on either of them.
The next three subsections explain why $\sqrt n$ always suffices, why hidden directions can enforce it, and why they must exist if an eigenprojection varies on a regular set.

\subsection{A strategy with square-root regret}

\begin{theorem}
\label{thm:upper}
For every $d$ and $S$ there is one strategy, which uses neither $n$ nor any lower bound on the spectrum of $\rho$, such that for all $0<a\le1/d$ and $n\ge1$
\begin{equation}
\sup_{\rho\succeq aI}R_n(\rho)\le C_0\,\frac{d^2B^2}{a^3}\,\sqrt n
\label{eq:upper}
\end{equation}
with a universal constant $C_0$.
\end{theorem}

The strategy explores in rounds $1,4,9,\dots$ with a fixed informationally complete measurement and payoff one, and otherwise plays the optimal bet of a regularized estimate of $\rho$.
On events where the estimate remains uniformly positive definite, the loss is bounded by a constant times the squared estimation error; regularization controls the remaining events.
We did not optimize the dependence on $d$, $B$ and $a$. For separability one can take $B=d$.

The bound diverges as the smallest eigenvalue $a$ goes to zero, and all our rates refer to fixed sets of full-rank states. This is not only a matter of the proof: for a pure qubit state the information in Fig.~\ref{fig:mech}(b) does not vanish with the tilt. Which rate holds if the state approaches the boundary while $n$ grows is open.

In the language of linear bandits, $g(\rho)$ is the support function of the action set $\{\log E:E\in\cE,\,E\succ0\}$, evaluated at $\rho$. Under assumptions on noise, span and smoothness, a phased exploration-and-exploitation policy achieves an $O(\sqrt T)$ regret upper bound at each fixed nonzero parameter~\cite{rusmevichientong2010linearly}.
For stochastic linear bandits with a nonempty compact action set contained in the Euclidean unit ball, a parameter in the unit ball and conditionally 1-sub-Gaussian noise, Ref.~\cite{wang2026arm} proves an $O(d\sqrt n)$ bound in dimension $d$.
In the corresponding representation of spectral bets the action is $\log E$, whose norm diverges as $E$ approaches singularity, and no lower bound on $\lambda_{\min}(\rho)$ is given to the strategy, so we include a direct proof.

The theorem counts copies. Computing $E^*$ is a convex optimization with the constraint $\Tr\sigma E\le1$ for all $\sigma\in S$, which can be hard for separable states in high dimension; we make no claim of computational efficiency.

\subsection{No loss, no information}

Let $\rho_0\succeq aI$ with $a>0$ and let
\begin{equation}
E^*(\rho_0)=\sum_{\alpha=1}^k\lambda_\alpha P_\alpha
\end{equation}
with distinct $\lambda_\alpha$, $k\ge2$, and smallest gap $\delta$.

\begin{definition}
A traceless Hermitian $X$ is \emph{hidden} at $\rho_0$ if $P_\alpha XP_\alpha=0$ for all $\alpha$.
\end{definition}

This condition makes $X$ invisible to the optimal measurement $\{P_\alpha\}$ and to each of its refinements within the eigenspaces, which are equally good for betting.
For degenerate eigenvalues it is stronger than $\Tr P_\alpha X=0$.
The next lemma extends the statement to all actions that are nearly optimal.
Let $h(u)=u-1-\log u$, which is nonnegative and vanishes only at $u=1$.

\begin{lemma}
\label{lem:info}
For every action $\act$ with measurement $\{M_i\}$ and payoffs $x_i>0$,
\begin{equation}
\ell_{\rho_0}(\act)\ \ge\ a\sum_{i,\alpha}\Tr(P_\alpha M_i)\,h(x_i/\lambda_\alpha).
\label{eq:key}
\end{equation}
Consequently, if $X$ is hidden at $\rho_0$ and $\rho_0+\theta X\succeq\frac a2I$, the outcome distributions of any action satisfy
\begin{equation}
\KL(P_{\rho_0}\|P_{\rho_0+\theta X})\le\frac{20\,\norm{X}_\infty^2}{a^2\,h(1+\delta/2B)}\;\theta^2\,\ell_{\rho_0}(\act).
\label{eq:info}
\end{equation}
\end{lemma}

Inequality~\eqref{eq:key} follows from the tangent inequality of the operator logarithm at $E^*(\rho_0)$ together with the optimality condition.
Each payoff $x_i$ can be close to at most one eigenvalue $\lambda_\alpha$, so a measurement element that overlaps with two eigenspaces is penalized no matter how it is paid.
An element supported in a single eigenspace has $\Tr M_iX=0$ for every hidden $X$; only elements supported across eigenspaces contribute information about hidden perturbations.

In particular, by Eq.~\eqref{eq:key} with zero loss, every element of a measurement that is optimal at $\rho_0$ is supported in one eigenspace of $E^*(\rho_0)$. Since the supports of all elements span the whole space, a single measurement is optimal for all states in $K$ if and only if the operators $E^*(\rho)$, $\rho\in K$, commute with each other.

\begin{proposition}
\label{prop:lower}
Suppose $E^*(\rho_0)$ has at least two distinct eigenvalues. Let $\rho_\theta\in\cD$ be defined for $\theta$ in a neighbourhood of zero with $\rho_\theta=\rho_0+\theta X+O(\theta^2)$, where $X$ is hidden at $\rho_0$, and suppose that $\norm{E^*(\rho_\theta)-E^*(\rho_{-\theta})}_2\ge\kappa|\theta|$ for small $\theta$ and some $\kappa>0$.
Then there are $b,c>0$ and $n_0$, depending only on $S$, $d$ and the local curve, such that for every strategy and every $n\ge n_0$, with $\theta=bn^{-1/4}$,
\begin{equation}
\max\{R_n(\rho_0),R_n(\rho_\theta),R_n(\rho_{-\theta})\}\ge c\sqrt n.
\end{equation}
\end{proposition}

If $b$ is small enough and the regret at $\rho_0$ is below $\sqrt n$, the information bound, extended to curves in Appendix~\ref{app:info}, and Pinsker's inequality bound the total variation distance between the histories for $\rho_\theta$ and $\rho_{-\theta}$ by $1/2$.
The two states need different bets, and failing to distinguish them costs of order $n\theta^2\sim\sqrt n$ for at least one of them.
The proof determines the order only; Proposition~\ref{prop:circle} gives a separate bound with explicit constants for one qubit.

\subsection{Moving eigenprojections imply harmful hidden directions}

Proposition~\ref{prop:lower} requires a hidden perturbation that changes the optimal bet.
Its existence somewhere in a regular set, which in other models has to be assumed or checked, follows from variation of the eigenprojections, without any smoothness assumption on the boundary of $S$.
Let $L=\log E^*$.
The envelope theorem gives $Dg(\rho)[Y]=\Tr L(\rho)Y$ for traceless $Y$, so at almost every point the Hessian of the convex function $g$ is the symmetric bilinear form $(X,Y)\mapsto\Tr X\,DL(\rho)[Y]$.
If no hidden $X$ changed $L$, then by symmetry no perturbation $Y$ would change $L$ in a hidden direction, and first-order perturbation theory would keep every eigenprojection fixed.

\begin{proposition}
\label{prop:rigid}
Let $U$ be regular.
If for almost every $\rho\in U$ the derivative $DL(\rho)[X]$ vanishes for all $X$ hidden at $\rho$, then the eigenprojections of $E^*$ are constant on $U$.
\end{proposition}

The derivative exists almost everywhere because $E^*$ is locally Lipschitz.
A related theorem of \'Evard~\cite{evard1985matrix}, stated as Theorem 3.13 of Ref.~\cite{maouche2020commutable}, gives pairwise commutation for a continuously differentiable family of diagonalizable matrices on a real interval when the number of distinct eigenvalues is constant and each matrix commutes with its derivative.
What is specific to our problem is that the symmetry of the Hessian turns the absence of harmful hidden directions into such a commutation relation.

\subsection{Simple null hypotheses and general evidence}

\begin{corollary}
\label{cor:simple}
If $S=\{\sigma\}$ with $\sigma$ of full rank, then case (c) of Theorem~\ref{thm:class} applies to every compact $K\subset\cD$ with nonempty interior: the worst-case and the average cost are $\Theta_K(\sqrt n)$.
\end{corollary}

This includes $K=\{\rho\succeq aI\}$ with $0<a<1/d$, that is, no prior knowledge apart from a lower bound on the spectrum.
For a simple null hypothesis a source that may change its state from round to round is the same as a source of independent copies.

\begin{theorem}
\label{thm:iidevidence}
Theorem~\ref{thm:class}, Proposition~\ref{prop:lower} and Corollaries~\ref{cor:simple} and~\ref{cor:sym} remain true if the wealth $W_n$ is replaced by arbitrary statistics $Z_n$ that satisfy Eq.~\eqref{eq:iidvalid}, with infima over all pairs of a measurement strategy and such a statistic.
\end{theorem}

The measurements are still adaptive, act on one copy at a time and leave only classical records; only the statistic is arbitrary.
The proof (Appendix~\ref{app:eprocess}) has two steps.
Let $\sigma_\rho\in S$ be the least favourable null state for $\rho$, with $D_M(\rho\|\sigma_\rho)=g(\rho)$, and let $M(\rho)$ be the outcome distribution of a measurement $M$.
Jensen's inequality and the chain rule give, for the measurements $M_t$ of the strategy,
\begin{multline}
n\,g(\rho)-\E_\rho\log Z_n\\
\ge\E_\rho\sum_{t\le n}\big[g(\rho)-\KL(M_t(\rho)\|M_t(\sigma_\rho))\big].
\label{eq:mainloss}
\end{multline}
Every term on the right is nonnegative and depends on the measurement alone, not on payoffs.

Second, no measurement makes this loss small for two states whose optimal bets fail to commute at first order. Under the hypotheses of Proposition~\ref{prop:lower} there is $c>0$ such that for small $\theta$ and every measurement $M$
\begin{equation}
\sum_{\rho\in\{\rho_\theta,\rho_{-\theta}\}}\big[g(\rho)-\KL(M(\rho)\|M(\sigma_\rho))\big]\ge c\,\theta^2 .
\label{eq:maintwo}
\end{equation}
So it does not help to choose the payoffs in retrospect: what is lost is lost in the measurement.

The logarithmic lower bound also uses that the odds have to be learned, and its general form uses the nonempty interior in Theorem~\ref{thm:class}(b): Appendix~\ref{app:eprocess} contains a line segment of states on which the optimal bets vary and the minimax regret of betting is of order $\log n$, while such statistics achieve bounded regret.

\section{Testing separability}
\label{sec:ent}

Martingale methods have been used to certify entanglement in the presence of correlated noise~\cite{dirkse2020witnessing}, prediction-based ratios, which learn an evidence-generating factor from past trials, are known in tests of local realism~\cite{zhang2013efficient}, and adaptive protocols for entanglement detection are studied as preparation games~\cite{weilenmann2021preparation}.
Here we ask what it costs to learn the measurement itself.
Each copy is an entire bipartite system: entangling measurements within a pair are allowed, joint measurements on several pairs are not.

This describes the verification of a source whose two outputs are available in the same laboratory, for example two qubits of one processor, where a projection onto a Bell state takes a two-qubit gate and a readout. For distant parties, who can only use local operations and classical communication, the set of measurements is smaller, and already the best rate for a known state can be lower; we return to this at the end of the section.

\begin{corollary}
\label{cor:sym}
Let a connected Lie group act on $\mathbb C^d$ by a continuous unitary representation $u$ such that $uSu^\dagger=S$ and only multiples of the identity commute with all $u$.
\begin{enumerate}
\item[(i)] For every $\rho_0\in\cD\setminus S$ there is a generator $\Gamma=\Gamma^\dagger$ of the representation with
\[
X=i[\Gamma,\log E^*(\rho_0)]\neq0 .
\]
The perturbation $X$ is hidden at $\rho_0$, and there are $b,c>0$ and $n_0$ such that for every strategy and every $n\ge n_0$, with $\theta=bn^{-1/4}$,
\begin{equation}
\max_{\varepsilon\in\{-1,0,1\}}R_n(\rho_0+\varepsilon\theta X)\ge c\sqrt n .
\label{eq:three}
\end{equation}
\item[(ii)] For every compact $K\subset\cD$ whose interior is not contained in $S$, the worst-case and the average cost over $K$ are $\Theta_K(\sqrt n)$. In particular, for convex compact $K\subset\cD$ with nonempty interior, $\RR_n(K)=0$ if $K\subset S$ and $\RR_n(K)=\Theta_K(\sqrt n)$ otherwise.
\item[(iii)] There is a Borel function $c:\cD\setminus S\to(0,\infty)$ such that for every sequence of strategies $\pi_n$, which may depend on the horizon $n$,
\[
\limsup_{n\to\infty}\frac{R_n^{\pi_n}(\rho)}{\sqrt n}\ge c(\rho)
\]
for almost every $\rho\in\cD\setminus S$. The exceptional null set may depend on the sequence.
\end{enumerate}
\end{corollary}

The set of separable states of two systems, or of fully separable states of several, satisfies the assumption with the group of local unitaries.
For every full-rank entangled state $\rho_0$ the two neighbouring states in Eq.~\eqref{eq:three} lie at distance proportional to $n^{-1/4}$ from $\rho_0$, in a direction that does not depend on the strategy. For every strategy and every sufficiently large $n$, at least one of the three states incurs regret of at least $c\sqrt n$.
The minimum average regret is also of order $\sqrt n$ over every compact set of full-rank states whose interior contains an entangled state.

A strategy tailored to one state has no regret there. For each prescribed sequence of strategies, however, almost every full-rank entangled state incurs regret of at least $\frac12c(\rho)\sqrt n$ for infinitely many $n$, by (iii). In particular, the full-rank entangled states at which the sequence achieves regret $o(\sqrt n)$ form a null set. We do not claim such a bound for all large $n$, and null sets refer to the full state space, not to families of lower dimension.
By Theorem~\ref{thm:iidevidence} all of this also holds for tests that need only be valid for independent copies of a fixed unknown separable state.

The reason is the invariance of the optimal growth rate under local unitaries.
Differentiation of $g$ along a unitary orbit gives $\Tr L(\rho)\,i[\Gamma,\rho]=0$ at every full-rank state, with $L=\log E^*$.
Comparing this identity at two nearby states shows that the hidden perturbation $X=i[\Gamma,L(\rho_0)]$ separates the optimal bets linearly in $\theta$, and $X\ne0$ for some $\Gamma$ because $L(\rho_0)$ is not a multiple of the identity if $\rho_0\notin S$.
This argument needs neither derivatives of $L$ nor regular sets.

Proposition~\ref{prop:coarse} gives the contrast.
Let $P$ project onto a maximally entangled state of two qubits.
All separable states satisfy $\Tr P\sigma\le\frac12$, so rejecting the larger null hypothesis $S_P=\{\sigma:\Tr P\sigma\le\frac12\}$ also certifies entanglement.
For every convex compact $K\subset\cD$ with nonempty interior and $K\not\subset S_P$ the minimax regret against $S_P$ is only of order $\log n$.
This regret is measured relative to the best growth rate against $S_P$, which never exceeds the one against separability and vanishes for every state with $\Tr P\rho\le\frac12$, including some entangled ones.

\emph{Isotropic states.}
Consider two qubits in the state
\begin{equation}
\rho_{F,P}=FP+\tfrac{1-F}{3}(I-P),\quad \tfrac12<F<1,
\end{equation}
with $P$ the projector onto a maximally entangled state.
The optimal bet against separable states is
\begin{equation}
E^*(\rho_{F,P})=2FP+2(1-F)(I-P).
\label{eq:iso}
\end{equation}
If $P$ is known and $F$ ranges over a fixed interval $[F_-,F_+]$ with $\frac12<F_-<F_+<1$, predicting the outcomes of $\{P,I-P\}$ gives minimax regret $\Theta(\log n)$.
If $F$ is fixed and known and $P$ ranges over a nonempty relatively open subset of its orbit under local unitaries, the minimax regret is $\Theta(\sqrt n)$.

This example has the depolarized-state geometry of Ref.~\cite{yuan2026decoherence}: the bet with a wrong projector $\hat P$ loses $\frac{4F-1}3\log\frac F{1-F}\,(1-\Tr P\hat P)$, which is proportional to the excess failure probability of the check $\hat P$ studied there. We make no separate claim of novelty for its square-root rate.

\emph{Local measurements.}
If only local operations and classical communication are available within a pair, the regret has to be measured relative to the best local rate.
For isotropic states with known $P$ this rate is explicit.
Consider a single two-outcome measurement that internally chooses one of the three Pauli bases uniformly at random, measures both qubits in this basis, adapted to $P$ by a local unitary, and reports whether the result is one that occurs for $P$. The choice of the basis is not available to the source when it selects the state.

The result has probability $\Tr\Omega\rho$ with $\Omega=(I+2P)/3$~\cite{zhu2019optimal}, which is at most $\frac23$ for separable states and equal to $\frac{1+2F}3$ for $\rho_{F,P}$.
The corresponding bet has the growth rate
\begin{equation}
g_{\rm loc}(F)=\KL\Big(\big(\tfrac{1+2F}3,\tfrac{2-2F}3\big)\Big\|\big(\tfrac23,\tfrac13\big)\Big),
\label{eq:local}
\end{equation}
and no local measurement does better, because by Proposition 23 of Ref.~\cite{rippchen2024locally} Eq.~\eqref{eq:local} is the locally measured relative entropy between $\rho_{F,P}$ and the separable state $\rho_{1/2,P}$.

It is \nLocSix, \nLocSevenFive{} and \nLocNine{} times the rate $g$ of joint measurements for $F=0.6$, $0.75$ and $0.9$.
If only $F$ has to be learned, the minimax regret relative to $g_{\rm loc}$ is again of order $\log n$ (Appendix~\ref{app:cor}).

For unknown $P$, and in general, the spectral measurement of $E_{\act}$ need not be implementable locally, and the reduction to a single positive operator used in Sec.~\ref{sec:setting} is not available.
Restricted measurements of relative entropies of entanglement are studied in Refs.~\cite{christandl2018random,piani2009relative,li2014squashed}. We leave the classification of learning costs under this restriction open.

\section{Operational consequences}
\label{sec:oper}

\subsection{Additional copies}

Lost evidence translates into additional copies.
Consider tests that measure one copy at a time, stop at a random time $\tau$ and then reject the null hypothesis, with $\tau=\infty$ if they never do.
A test has level $\alpha$ if $\Pr_\sigma(\tau<\infty)\le\alpha$ for independent copies of every fixed $\sigma\in S$. Write $h_\alpha=\log(1/\alpha)$.
For a known $\rho\in\cD\setminus S$ the infimum of $\E_\rho\tau$ over all tests of level $\alpha$ lies between $h_\alpha/g(\rho)$ and $(h_\alpha+\log B)/g(\rho)$ (Appendix~\ref{app:stop}).
For an unknown $\rho\in K$ let
\begin{equation}
\Delta_\alpha(K)=\inf\sup_{\rho\in K}\Big(\E_\rho\tau-\frac{h_\alpha}{g(\rho)}\Big),
\end{equation}
where the infimum is over all tests of level $\alpha$.

\begin{theorem}
\label{thm:stop}
Let $K\subset\cD$ be compact with nonempty interior and $K\cap S=\emptyset$. As $\alpha\to0$,
\begin{enumerate}
\item[(i)] $\Delta_\alpha(K)=\Theta_K(\sqrt{h_\alpha})$ if $K$ is as in Theorem~\ref{thm:class}(c) or $S$ is as in Corollary~\ref{cor:sym}, and the same holds if the supremum is replaced by the average over $K$;
\item[(ii)] $\Delta_\alpha(K)=\Theta_K(\log h_\alpha)$ if $K$ is convex and the operators $E^*(\rho)$, $\rho\in K$, commute with each other.
\end{enumerate}
The upper bounds are attained by betting strategies that stop when the wealth reaches $1/\alpha$, which have level $\alpha$ even for sources whose null state changes from round to round.
\end{theorem}

The benchmark $h_\alpha/g(\rho)$ in $\Delta_\alpha$ is not itself the optimum for known $\rho$, but since $g$ is bounded away from zero on $K$, replacing it by this optimum changes $\Delta_\alpha(K)$ by at most a constant that does not depend on $\alpha$.
For separability, $K$ can be a small ball around any full-rank entangled state. Not knowing the state then costs of order $\sqrt{\log(1/\alpha)}$ additional copies, whereas for a test of the fidelity with a pure target state and a ball outside the corresponding null set it costs only of order $\log\log(1/\alpha)$.

The lower bound transfers the regret at a fixed horizon to the random time $\tau$.
Let $\rho\succeq aI$ on $K$. One round changes the likelihood ratio between $\rho$ and its least favourable null state by a factor of at most $B/a$, so a test of level $\alpha$ rarely stops early:
\begin{equation}
\Pr_\rho(\tau<N)\le e^{-h_\alpha/2},\qquad N=\Big\lfloor\frac{h_\alpha}{2\log(B/a)}\Big\rfloor .
\end{equation}

In case (i) the measurements lose evidence of order at least $\sqrt N$ up to round $N$, by Eqs.~\eqref{eq:mainloss} and~\eqref{eq:maintwo} and an information bound (Appendix~\ref{app:eprocess}), and this evidence has to be made up by additional copies.
In case (ii) a common optimal measurement exists and need not lose anything. The lower bound of order $\log N$ comes instead from the odds: for a mixture of alternatives with a common least favourable null state, the loss is bounded below by the accumulated posterior variance of the unknown parameter.

The theorem concerns tests that stop only to reject. Stopping early in favour of the null hypothesis, or candidate sets that touch $S$, are not covered.

\subsection{Quantum memory}

The square-root cost is a consequence of measuring few copies at a time.
We show this for the maximally mixed null state, where a joint measurement of all copies does not increase the best rate for known $\rho$: $n\,g(\rho)=n\,D(\rho\|I/d)$ is also the largest value of $\E_\rho\log Z_n$ over all joint measurements of $n$ copies and statistics $Z_n$ that satisfy Eq.~\eqref{eq:iidvalid}.

\begin{proposition}
\label{prop:memory}
Let $S=\{I/d\}$ and let $K\subset\cD$ be compact with nonempty interior.
\begin{enumerate}
\item[(i)] Fix an integer $b\ge1$ and divide the copies into successive blocks of size $b$, with a possibly shorter last block. If each block may be measured jointly, in a way that depends on all earlier outcomes and on private randomness, but no quantum system is kept between blocks, the minimax regret over $K$ after $n$ copies is $\Theta_{K,b}(\sqrt n)$.
\item[(ii)] If all $n$ copies may be measured jointly, it is $\Theta_K(\log n)$.
\end{enumerate}
Both statements allow arbitrary statistics that satisfy Eq.~\eqref{eq:iidvalid}.
\end{proposition}

Part (ii) is a consequence of universal quantum coding~\cite{hayashi2009universal}. The statistic used there depends only on a Young diagram, which can be measured while the copies arrive with a quantum memory of $O(\log n)$ qubits for fixed $d$~\cite{cervero2023weak}. What a memory of fixed size that is kept between rounds can achieve is open.

The separation also occurs for some composite null hypotheses. For one qubit let $S=\{(I+sZ)/2:0\le s\le\frac12\}$ and let $K$ be a closed ball of full-rank states with $\Tr\rho Z<0$. Then both statements hold, with the same optimal rate $D(\rho\|I/2)$ (Appendix~\ref{app:memory}). We do not know which composite null sets behave in this way, in particular if joint measurements increase the optimal rate for known states, nor how the cost depends on a block length that grows with $n$.

\subsection{Explicit constants for one qubit}

For one qubit a Bayesian argument gives a lower bound with explicit constants, which can be compared with the performance of a strategy for the same problem. The lower bound follows the use of a van Trees inequality with a rotating test function in Ref.~\cite{yuan2026decoherence}.

\begin{proposition}
\label{prop:circle}
Let $S=\{I/2\}$ and $0<r<1$, and let the Bloch vector of $\rho$ lie on a circle of radius $r$ around the origin in a known plane.
\begin{enumerate}
\item[(i)] For every strategy that measures one copy at a time and keeps only classical information between rounds, and every statistic that satisfies Eq.~\eqref{eq:iidvalid}, the regret averaged over the uniform distribution on the circle is at least
\begin{equation}
\frac{1-r}{2(1+r)}\left[\Big(16+\frac{2r^2n}{1-r}\Big)^{1/2}-4\right].
\label{eq:circle}
\end{equation}
\item[(ii)] If $r$ and $n$ are known, there are betting strategies whose regret is at most $\big[(1-r^2)^{1/2}\operatorname{artanh}(r)+o(1)\big]\sqrt n$ as $n\to\infty$, uniformly over the circle.
\end{enumerate}
\end{proposition}

\begin{table}[t]
\caption{Coefficients of $\sqrt n$ in Proposition~\ref{prop:circle}: limit of the lower bound (i), which holds for the average and hence for the worst case over the circle, and upper bound (ii).}
\label{tab:circle}
\footnotesize
\renewcommand{\arraystretch}{1.15}
\begin{tabular*}{\columnwidth}{@{\extracolsep{\fill}}lccc@{}}
\toprule
 & $r=0.3$ & $r=0.6$ & $r=0.9$ \\
\midrule
lower bound (i) & \nCircThree & \nCircSix & \nCircNine \\
upper bound (ii) & \nCircUpThree & \nCircUpSix & \nCircUpNine \\
ratio & \nCircRatioThree & \nCircRatioSix & \nCircRatioNine \\
\bottomrule
\end{tabular*}
\end{table}

The lower bound also applies to the worst case over the circle, and its coefficient of $\sqrt n$ tends to $r[(1-r)/2]^{1/2}/(1+r)$. Table~\ref{tab:circle} compares it with the coefficient in (ii).
The ratio of the two is $\sqrt2\,(1+r)^{3/2}\operatorname{artanh}(r)/r$. It tends to $\sqrt2$ as $r\to0$ and diverges as $r\to1$, so the bounds nearly determine the constant for weakly polarized states but not near the pure-state boundary.

The strategy first locates the direction with $o(\sqrt n)$ copies, then refines the estimate by measurements at a small tilt, and finally bets along the refined direction. For a fixed tilt the second stage uses $\Theta(\sqrt n)$ copies. To attain the coefficient in (ii) the tilt tends to zero slowly, and the second stage then uses more than order $\sqrt n$ but still $o(n)$ copies.

\section{Numerical illustration}
\label{sec:num}

We simulated explicit strategies to check the predicted rates and constants of these strategies.
The simulations do not test minimax optimality, which rests on the proofs.
In every round we add the exact conditional expected loss of the selected action, so the only randomness is in the data from which the strategy learns, and we average over \nTraj{} trajectories.
Appendix~\ref{app:num} contains the derivations and all details of the strategies.

\emph{Strategies.}
For an unknown Bloch vector and $S=\{I/2\}$ the strategy explores in $c\sqrt n+O(1)$ of the first $n$ rounds, where $c>0$ is a parameter. It then measures $X$, $Y$, $Z$ in turn with payoff one. After $N$ explorations with sample means $\bar{\mathbf r}$ it plays the spectral bet $I+\hat{\mathbf r}\cdot\boldsymbol\sigma$ in all other rounds, with
\begin{equation}
\hat{\mathbf r}=(1-N^{-1/2})\,\bar{\mathbf r}/\max\{1,|\bar{\mathbf r}|\}.
\label{eq:shrink}
\end{equation}
For a fixed state with $0<r<1$,
\begin{equation}
R_n=\Big(g\,c+\frac{K_D}{c}\Big)\sqrt n+O(n^{1/4}),
\label{eq:KD}
\end{equation}
with an explicit $K_D(\mathbf r)$.

For isotropic states with known $F$ and unknown $P$ the strategy explores at the same times with the nine products of two Pauli operators, and otherwise plays Eq.~\eqref{eq:iso} with the maximally entangled projector closest to the sample correlations. If $P$ is aligned with the measured axes, as in our simulations,
\begin{equation}
R_n=\Big(g\,c+\frac{27\ln\frac F{1-F}}{4wc}\Big)\sqrt n+O(\log n)
\label{eq:KE}
\end{equation}
with $w=(4F-1)/3$.

If only the success probability $p$ of a known two-outcome measurement is unknown, the strategy performs this measurement in every round and bets according to the past frequency of successes, clipped to $[0.55,0.98]$. For fixed $p\in(0.55,0.98)$ its regret is $\frac12\ln n+O(1)$.

\begin{table}[t]
\caption{Finite-horizon checks of the leading predictions, unknown direction, $c=1$. Exponent: slope of the logarithm of the mean regret between $n=10^7$ and $10^8$. Ratio: mean regret at $n=10^8$ divided by the leading term, with two standard errors. A setting passes if the exponent lies in $0.50\pm0.03$ and the ratio within $10\%$ of one; both criteria were fixed before the run and apply to the point estimates. Tilted Bloch vectors point along $(3,4,-2)$.}
\label{tab:const}
\footnotesize
\setlength{\tabcolsep}{2pt}
\begin{tabular*}{\columnwidth}{@{\extracolsep{\fill}}llccc@{}}
\toprule
 & & exponent & ratio & pass \\
\midrule
qubit & $r=0.3$, $z$ axis & \nQubitExpThreeZ & $\nQubitRatioThreeZ\pm\nQubitErrThreeZ$ & yes \\
 & $r=0.3$, tilted & \nQubitExpThreeT & $\nQubitRatioThreeT\pm\nQubitErrThreeT$ & yes \\
 & $r=0.6$, $z$ axis & \nQubitExpSixZ & $\nQubitRatioSixZ\pm\nQubitErrSixZ$ & yes \\
 & $r=0.6$, tilted & \nQubitExpSixT & $\nQubitRatioSixT\pm\nQubitErrSixT$ & yes \\
 & $r=0.9$, $z$ axis & \nQubitExpNineZ & $\nQubitRatioNineZ\pm\nQubitErrNineZ$ & no \\
 & $r=0.9$, tilted & \nQubitExpNineT & $\nQubitRatioNineT\pm\nQubitErrNineT$ & no \\
\midrule
isotropic & $F=0.6$ & \nEntExpSix & $\nEntRatioSix\pm\nEntErrSix$ & yes \\
 & $F=0.75$ & \nEntExpSevenFive & $\nEntRatioSevenFive\pm\nEntErrSevenFive$ & yes \\
 & $F=0.9$ & \nEntExpNine & $\nEntRatioNine\pm\nEntErrNine$ & yes \\
\bottomrule
\end{tabular*}
\end{table}

\emph{Results.}
The strategies, the leading-order predictions and the acceptance criteria were specified before the recorded run (Appendix~\ref{app:num}). Of the \nDeciding{} prespecified checks \nDecidingOk{} passed, so the aggregate criterion, which required all of them, was not met. The checks are the nine rows of Table~\ref{tab:const}, three logarithmic slopes and four counts of false rejections.
Both failures occurred for the qubit with $r=0.9$, and each violated both criteria: the exponents exceed $0.53$ and the ratios at $10^8$ copies lie below $0.90$.
We kept the thresholds and the data.

\begin{figure*}[t]
\includegraphics{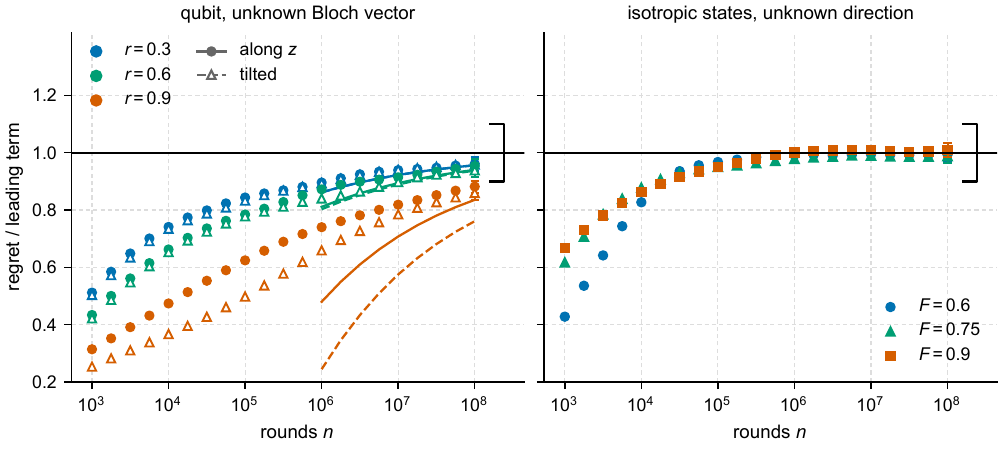}
\caption{Mean regret divided by the leading term for $c=1$. Left: qubit with unknown Bloch vector; filled circles and open triangles are Bloch vectors along $z$ and tilted ones. The solid and broken lines, drawn for $n\ge10^6$, include the $n^{1/4}$ term of Appendix~\ref{app:num} for these two orientations; this term was not part of the prespecified comparison. Right: isotropic two-qubit states with unknown entanglement direction. Coloured error bars at $n=10^8$: two standard errors. The bracket to the right of the data is the interval $[0.9,1.1]$ specified before the run for $n=10^8$ only.}
\label{fig:const}
\end{figure*}

The next term of the expansion, derived separately and not part of the criteria, is negative and of relative order $n^{-1/4}$, with a coefficient that grows near the pure-state boundary. It accounts for the direction of both deviations but overestimates their size at $r=0.9$ (Fig.~\ref{fig:const}).
Near pure states the leading term alone is therefore not a reliable quantitative prediction, even at $10^8$ copies.

\begin{figure*}[t]
\includegraphics{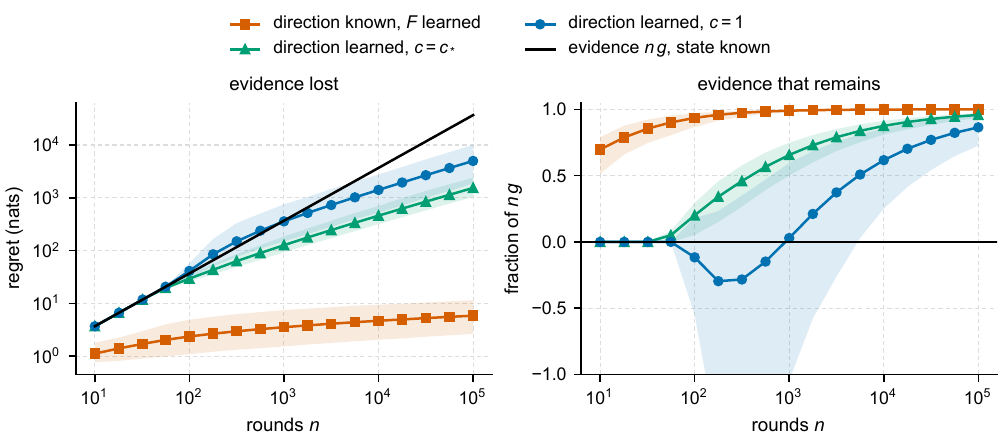}
\caption{Isotropic state with $F=0.9$ tested against separability, descriptive grid of short horizons. In one task the direction is known and $F$ is learned, in the other $F$ is known and the direction is learned, with $c=1$ or with $c_*=\big[27\ln\frac F{1-F}/(4wg)\big]^{1/2}$, which minimizes the leading term within this family of strategies. Left: mean regret and, as a black line, the expected log-wealth $n\,g(\rho)$ of an experimenter who knows the state. Right: estimated expected log-wealth of the strategies as a fraction of $n\,g(\rho)$; the vertical axis is cut at $-1$. Bands: pointwise 5th to 95th percentiles over trajectories of the cumulative conditional expected loss $L_n$ (left) and of $1-L_n/[n\,g(\rho)]$ (right). They do not describe the fluctuations of the realized wealth.}
\label{fig:ent}
\end{figure*}

\emph{What remains for the experimenter.}
Figure~\ref{fig:ent} shows the evidence that is left for $F=0.9$.
At $10^3$ copies an experimenter who knows the state collects $n\,g=\nNetIdeal$ nats on average.
The strategy with known direction keeps \nNetKnown{} and the strategy that learns the direction with $c=c_*$ keeps \nNetBest, with standard errors below one nat.
With $c=1$ almost nothing is left: a later enumeration of all outcome counts of the explorations gives an expected log-wealth of \nNetExact{} nats, about one percent of $n\,g$, and the estimates at the recorded horizons from $100$ to $562$ copies are negative.
At $10^5$ copies the last two strategies keep $\nNetBestPct\%$ and $\nNetOnePct\%$ of $n\,g$.

A simple scale follows from the leading terms. Minimized over $c$, the leading term of the regret equals the total evidence $n\,g$ at about \nBreakNine, \nBreakSevenFive{} and \nBreakSix{} copies for $F=0.9$, $0.75$ and $0.6$. The expansion need not be accurate at such horizons, so these numbers indicate orders of magnitude.
All of these statements concern particular strategies and the expected log-wealth at fixed horizons. They bound neither the optimal cost of learning from below nor the probability of crossing a rejection threshold.

\emph{False rejection.}
We also counted how often the wealth reached $1/\alpha$ under two sources that satisfy the null hypothesis. All four counts are below the limits specified before the run (Appendix~\ref{app:num}).
These checks concern a finite horizon; the general guarantee follows from Sec.~\ref{sec:setting}.

\section{Relation to earlier work}
\label{sec:related}

\emph{Uninformative decisions.}
The rate $\sqrt n$, the logarithmic rate and the idea that near-optimal decisions may reveal too little are not new.
For posted prices with an unknown demand curve, square-root lower bounds go back to Kleinberg and Leighton~\cite{kleinberg2003value}. In parametric demand models the worst-case regret is of order $\sqrt T$ in general and $\log T$ for well-separated demand curves~\cite{broder2012dynamic}, and for linear demand the rate is logarithmic instead of square-root if the expected demand at an incumbent price is known~\cite{keskin2014dynamic}.
Square-root rates are also known for the optimal Bayes risk of linear bandits with a spherical action set, Gaussian noise and a Gaussian prior in fixed dimension~\cite{rusmevichientong2010linearly}, and, up to logarithmic factors, for the online linear-quadratic regulator with unknown dynamics~\cite{simchowitz2020naive}. Quantum bandits with all rank-one projectors as actions and all states as environments have a square-root minimax lower bound~\cite{lumbreras2022bandits}.
Related work bounds the information that low-regret policies collect~\cite{banerjee2023exploration} and studies uninformative optimal decisions in adaptive control~\cite{ziemann2021uninformative,ziemann2022lqg}.

In a linear bandit with additive noise that does not depend on the parameter, an observation carries information only about the inner product of parameter and action. Suppose that the parameter domain is open and that the optimal action $x_*(\vartheta)$ is locally unique and differentiable with $\langle\vartheta,x_*\rangle>0$. Invariance under positive rescaling gives $Dx_*[\vartheta]=0$. Whenever $Dx_*[v]\ne0$, the direction $v-\vartheta\langle x_*,v\rangle/\langle x_*,\vartheta\rangle$ is therefore invisible to $x_*$ and has the same nonzero derivative.
The outcomes of a quantum measurement can reveal more than its expected log-payoff, so here the existence of such a direction has to be proved.

\emph{Classifications in control.}
The closest classifications are due to Liu.
In adaptive linear-quadratic control a parameter direction is called invisible if it leaves the closed-loop dynamics unchanged under the nominal optimal feedback~\cite{liu2026controller}.
Under Assumptions 1--3 of that reference, on neighbourhoods of radius proportional to $T^{-1/4}$, the local minimax regret is bounded if the derivative of the optimal gain vanishes, of order $\log T$ if it is nonzero but vanishes on every invisible direction, and of order $\sqrt T$ if it is nonzero on some invisible direction. If the nominal state-transition matrix is nonsingular, the logarithmic case extends to sufficiently small fixed neighbourhoods.
For the compact, affinely parameterized families of partially observed linear-quadratic-Gaussian systems studied in Ref.~\cite{liu2026lqg}, the minimax regret is bounded, logarithmic, sublinear polynomial with a rational exponent, or linear.

Our hidden perturbations and our lower bound follow this pattern, and neither the three rates nor their validity on fixed sets is specific to our work.
What is different is the origin of the hard directions. In these works the condition is evaluated for a given model. Here Proposition~\ref{prop:rigid} proves that a harmful hidden direction exists somewhere on every regular set where an eigenprojection varies, because $\log E^*$ represents the derivative of the convex function $g$ and the Hessian of $g$ is symmetric.

\emph{Quantum decision problems.}
The closest quantum result is due to Yuan and Shi~\cite{yuan2026decoherence}.
For a depolarized pure state on a known one-parameter orbit they bound the Fisher information obtained by an admissible instrument, one that is unital on average, by a multiple of its excess failure probability, and show, under assumptions on the prior and the parameter interval, that decoherence turns logarithmic into square-root regret.
For single-copy quantum bandits, Ng~\cite{collapse2026} proves that the spectral measurement of the known reward effect attains the measured relative entropy from an arm state to its confusing reward half-space. Proposition~\ref{prop:coarse} extends this reduction, whereas in the square-root case the operator itself has to be learned.
In a finite-horizon Kelly game with two known pure states, the measurements have been optimized by backward induction~\cite{meister2023kelly}.

\emph{Learning quantum states.}
For $S=\{I/2\}$ the loss of a spectral bet $2\tau$, with $\tau$ a state, is the relative entropy $D(\rho\|\tau)$.
In work extraction, the expected work lost by using a protocol designed for $\tau$ instead of $\rho$ is $\beta^{-1}D(\rho\|\tau)$ at inverse temperature $\beta$~\cite{lumbreras2026memory}. For processes with memory, the same reference proves a high-probability regret bound of order $\sqrt K$ in $K$ episodes, up to logarithmic factors, under a recovery condition and bounded rewards, and a lower bound on the expected regret with the same dependence on $K$ for fixed episode length.
For pure states polylogarithmic regret is achievable in fixed dimension, with cumulative infidelity~\cite{lumbreras2024pure,lumbreras2026anydim} or, for qubits, cumulative dissipation~\cite{lumbreras2025work} as the loss. This does not conflict with our lower bounds, which concern full-rank states and whose constants degenerate at the boundary.
In online prediction of density matrices with logarithmic loss~\cite{li2026online} the measurement effects are supplied by nature.

\emph{Betting and e-values.}
Growth-rate optimal e-variables for composite null hypotheses were introduced in Ref.~\cite{grunwald2024safe} and are characterized in general by the numeraire~\cite{larsson2024numeraire}; Ref.~\cite{ram2026optimal} determines the optimal growth rate against a general null hypothesis of independent and identically distributed data.
Relative to evidence that is optimal at each fixed horizon, anytime-valid processes have an iterated-logarithm cost in a Gaussian model~\cite{corenflos2026iterated}; our square-root cost is present at a single horizon.
Choosing between data sources while betting adds an exploration cost, and first-order optimal expected rejection times are achievable under the assumptions of Ref.~\cite{betting2026multiarmed}.

\emph{Sequential quantum tests.}
Sequential discrimination of two quantum states with a minimal expected number of copies is studied in Ref.~\cite{martinez2021sequential}.
Under constraints on the expected number of copies, optimal first-order error exponents are known for two specified full-rank states~\cite{li2022sequential} and for a specified full-rank state against a convex compact family of full-rank states~\cite{simpson2026composite}.
For composite hypotheses with a fixed unknown null state, Ref.~\cite{universal2025} constructs tests that alternate exploration and discrimination, the latter possibly with joint measurements.
For a known null state $\sigma$ that is not maximally mixed, a fixed bound on the type-I error and an unknown alternative $\rho$, no sequence of tests attains the type-II error exponent $D(\sigma\|\rho)$ for every $\rho$, even with collective measurements~\cite{universal2026qht}; there ignorance of the alternative lowers a first-order rate, whereas here it costs evidence of lower order.

Ref.~\cite{morelli2026sequential} studies sequential tests of a continuous quantum parameter up to a prescribed tolerance. For the purity of a qubit with unknown Bloch direction, its analysis of joint measurements on large batches recovers the leading expected sample size for a known direction, in a regime of small tolerance and large thresholds where the overshoot is negligible.
Certification of sources with memory and spot-checking are studied in Refs.~\cite{navarro2026certifying,zhang2026spot}, and confidence sequences for early stopping and tomography in Refs.~\cite{hart2026stopping,anytime2026tomography}.

\emph{Classical sequential design.}
In the sequential design of experiments~\cite{chernoff1959sequential}, second-order efficiency in a Bayesian sense and related control problems have been studied for finitely many hypotheses~\cite{keener1984second,lalley1986control}. The possible orders of the excess sample size for finitely many hypotheses and experiments include $\sqrt{\log(1/\alpha)}$~\cite{peng2026beyond}. There the excess arises from balancing the evidence against several rival hypotheses, in Theorem~\ref{thm:stop}(i) from learning a continuously varying optimal measurement, even for a single null state.

The logarithmic case has direct classical precedents. For one-sided sequential tests with a simple null hypothesis and a one-parameter exponential family, Pollak~\cite{pollak1978optimality} obtained, under his assumptions, a minimax expected information at stopping of $h_\alpha+\frac12\log h_\alpha+O(1)$ on compact parameter intervals separated from the null. Fellouris and Tartakovsky~\cite{fellouris2012mixture} sharpened this expansion under additional regularity assumptions, including continuity of the limiting mean overshoot.
If the information rate is bounded above and away from zero, the excess expected sample size has the same order as in Theorem~\ref{thm:stop}(ii), which treats composite quantum null hypotheses and adaptive measurements.
First-order lower bounds for tests of power one are given in Ref.~\cite{agrawal2025stopping}.

\section{Discussion}
\label{sec:disc}

\emph{Scope of the classification.}
Theorem~\ref{thm:class} gives worst-case rates for compact sets of full-rank candidate states with nonempty interior, and a matching result for the average cost in case (c).
Structural prior knowledge, that is a set without interior, can reduce the cost (Proposition~\ref{prop:visible}).
For adaptive control on fixed parameter families intermediate exponents such as $1/3$ occur~\cite{liu2026lqg}; we do not know whether they occur here for sets without interior.

For convex compact $K\subset\cD$ with nonempty interior, the remaining open case is that the optimal bets do not all commute but their eigenprojections are constant on every regular subset of the interior. Proposition~\ref{prop:wedge} is an example with logarithmic cost; we do not know whether this rate holds throughout that case.

\emph{Limitations.}
Except for Theorem~\ref{thm:stop}, our results concern expected logarithmic evidence at a fixed horizon.
For each fixed $\rho\notin S$ the strategy of Theorem~\ref{thm:upper} has regret $o(n\,g(\rho))$, but at moderate horizons, or if the growth rate is small, the loss can consume much of the available evidence (Fig.~\ref{fig:ent}).
Theorem~\ref{thm:stop} converts this loss into copies for tests that stop only to reject; we do not treat the power at a fixed horizon or tests that may also accept.

Betting strategies control false rejection even if each conditional null state depends on the history and the current action; by Theorem~\ref{thm:iidevidence} the weaker requirement of validity at a fixed horizon for independent copies leaves the rates unchanged in the cases covered by Theorem~\ref{thm:class}.
We assume finite dimension and full-rank alternatives and, except in Proposition~\ref{prop:memory}, measurements of one copy at a time with only classical information kept between rounds.

The regular sets have dense union, but we have not shown that its complement has measure zero.
The general lower bounds determine the order of the regret, not its size, and the dependence on dimension in Theorem~\ref{thm:upper} is polynomial but not optimized. Explicit lower bounds are available for a Bloch vector on a circle, where they differ from the best upper bound that we know by factors of \nCircRatioThree, \nCircRatioSix{} and \nCircRatioNine{} for $r=0.3$, $0.6$ and $0.9$. Corollary~\ref{cor:sym}(iii) concerns infinitely many horizons, not every large one.

\emph{Open questions.}
The first is the rate for local measurements, which are the relevant ones in many entanglement experiments.
The second is the role of quantum memory beyond Proposition~\ref{prop:memory}, for growing block lengths, for a quantum memory of fixed size and for general composite null hypotheses, where joint measurements can also change the optimal rate.
The third is how the cost interpolates between mixed and pure states. The expansion for our qubit strategy at fixed $c$ is not uniform as $r\to1$; its second term is small only for $n\gg(1-r)^{-4}$, which is a property of this strategy and not a proven crossover.

\section*{Data and code availability}
The simulation code, its tests, the recorded data, the scripts that generate all figures and experimental numbers, and the criteria fixed before the recorded run are available at \url{https://github.com/ZhiyiShao/sequential-quantum-betting}.

\emph{Author contributions.}
Z.S. directed the project, verified all results and takes full responsibility for the content. Claude (Anthropic) and Codex (OpenAI) were used for proof checking, code and figures, and drafting the text.
\bibliographystyle{quantum}
\bibliography{refs}
\onecolumn
\appendix
\section{Properties of the optimal bet}
\label{app:bet}

We write $F_\rho(E)=\Tr\rho\log E$ with value $-\infty$ for singular $E$, $L(\rho)=\log E^*(\rho)$, and $\cH$ is the space of traceless Hermitian matrices.
We use $0\cdot\infty=0$.
The initial history $H_0$ is trivial. In round $t$ the strategy draws a private random number $U_t$, with values in a standard Borel space, from a probability kernel that depends on $H_{t-1}$ but not on the unknown state, and chooses the action as a measurable function of $(H_{t-1},U_t)$. The history $H_t$ records $U_t$, the action and the outcome in addition to $H_{t-1}$, and stopping times refer to this filtration. The null source selects its state as a measurable function of $H_{t-1}$ and the action. The action space is the disjoint union, over the number of outcomes, of finite-dimensional Borel sets, and eigenprojections are ordered by eigenvalue. We take $n\ge1$.
For every strategy and $n$ the regret $\rho\mapsto R_n(\rho)$ is a Borel function with values in $[0,\infty]$, because the kernels above and the outcome probabilities $\Tr\rho M_i$ are jointly measurable in the state and the history, and so is the nonnegative loss.
Expected log-payoffs are well defined because $\sum_i\Tr(\rho M_i)(\log x_i)^+\le\Tr\rho E_{\act}\le B$.

\begin{lemma}
\label{lem:basic}
Let $\rho\in\cD$.
(i) $\cE$ is compact and $E\preceq BI$ for $E\in\cE$, so $0\le g(\rho)\le\log B$.
(ii) The maximizer $E^*(\rho)$ in Eq.~\eqref{eq:g} exists, is unique and is positive definite.
(iii) $\ell_\rho(\act)\ge g(\rho)-F_\rho(E_{\act})\ge0$ for every action, and $\ell_\rho(\act)=\infty$ if some $x_i=0$.
\end{lemma}
\begin{proof}
(i) $\lambda_{\min}(\sigma_0)\Tr E\le\Tr\sigma_0E\le1$, and $I\in\cE$.
(ii) $F_\rho$ is upper semicontinuous on $\cE$, is $-\infty$ on singular matrices, and is strictly concave on positive definite ones by Lemma~\ref{lem:concave}, whose curvature estimate does not use this lemma.
(iii) If $x_i=0$ then outcome $i$ has positive probability, since $\rho\succ0$ and $M_i\ne0$. Otherwise $E_{\act}\succ0$ and
\[
\ell_\rho(\act)=g(\rho)-F_\rho(E_{\act})+\Tr\rho\Big(\log E_{\act}-\sum_iM_i\log x_i\Big),
\]
where the last term is nonnegative by the operator Jensen inequality~\cite{hansen2003jensen} for the operator concave logarithm.
\end{proof}

\begin{lemma}
\label{lem:kkt}
If $\rho\succeq aI$ with $a>0$, then $aI\preceq E^*(\rho)\preceq BI$ and $D\log[E^*(\rho)](\rho)\in S$. In particular $\Tr G\,E\le1$ for all $E\in\cE$, where $G=D\log[E^*(\rho)](\rho)$, and $\Tr G\,E^*(\rho)=1$.
\end{lemma}
\begin{proof}
Write $E^*=E^*(\rho)$. Then $G=\int_0^\infty(E^*+s)^{-1}\rho(E^*+s)^{-1}ds\succ0$. The first-order optimality condition is $\Tr G(E-E^*)\le0$ for $E\in\cE$, and $\Tr GE^*=\Tr\rho\,D\log[E^*](E^*)=\Tr\rho=1$, so $\sup_{E\in\cE}\Tr GE=1$.
Suppose no $\sigma\in S$ satisfies $G\preceq\sigma$. Then $G$ lies outside the closed convex set $\{\sigma-P:\sigma\in S,P\succeq0\}$, and there is a Hermitian $A$ with $\Tr AG>\sup_{\sigma,P}\Tr A(\sigma-P)$. Finiteness of the right side forces $A\succeq0$, and $c=\sup_{\sigma\in S}\Tr A\sigma>0$ because $A\neq0$ and $\sigma_0\succ0$. Then $A/c\in\cE$ and $\Tr GA/c>1$, a contradiction.
So $G\preceq\sigma_*$ for some $\sigma_*\in S$. Since $\Tr E^*(\sigma_*-G)\le1-1=0$ and $E^*\succ0$, we get $G=\sigma_*$.
Finally $G\succeq a\int_0^\infty(E^*+s)^{-2}ds=a(E^*)^{-1}$ and $G\preceq I$ give $E^*\succeq aI$.
\end{proof}

\emph{Relation to the measured relative entropy.}
The variational formula $D_M(\rho\|\sigma)=\sup_{E\succ0}[\Tr\rho\log E+1-\Tr\sigma E]$~\cite{berta2015variational} gives $g(\rho)\le D_M(\rho\|\sigma)$ for every $\sigma\in S$. Conversely, for $\sigma_*=D\log[E^*(\rho)](\rho)\in S$ the operator $E^*(\rho)$ satisfies the first-order condition of this concave problem and $\Tr\sigma_*E^*(\rho)=1$, so $D_M(\rho\|\sigma_*)=g(\rho)$. Hence $g(\rho)=\min_{\sigma\in S}D_M(\rho\|\sigma)$.

\begin{lemma}
\label{lem:concave}
Let $a>0$, $\rho\succeq aI$ and $m=a/(2B^2)$. Then $g(\rho)-F_\rho(E)\ge m\norm{E-E^*(\rho)}_2^2$ for all $E\in\cE$.
\end{lemma}
\begin{proof}
For $0\prec E\preceq BI$ with eigenvalues $\epsilon_i$, Hermitian $H$ and $R_s=(E+s)^{-1}$,
\[
-D^2F_\rho(E)[H,H]=2\int_0^\infty\Tr\rho R_sHR_sHR_s\,ds\ge2a\int_0^\infty\Tr R_sHR_sHR_s\,ds=a\sum_{ij}\frac{|H_{ij}|^2}{\epsilon_i\epsilon_j}\ge\frac{a}{B^2}\norm H_2^2 .
\]
Here $R_sHR_sHR_s\succeq0$, and the equality follows by symmetrizing in $i,j$ and using $\int_0^\infty\big[\frac1{(\epsilon_i+s)^2(\epsilon_j+s)}+\frac1{(\epsilon_i+s)(\epsilon_j+s)^2}\big]ds=\frac1{\epsilon_i\epsilon_j}$.
Integrate along the segment from $E^*(\rho)$ to $E$ and use first-order optimality. For singular $E$ the left side is infinite.
\end{proof}

\begin{lemma}
\label{lem:lip}
Let $a>0$ and $\rho,\tau\succeq aI$. Then
\begin{gather*}
\norm{E^*(\rho)-E^*(\tau)}_2\le\tfrac{B^2}{a^2}\norm{\rho-\tau}_2,\qquad
\norm{L(\rho)-L(\tau)}_2\le\tfrac{B^2}{a^3}\norm{\rho-\tau}_2,\\
g(\rho)-F_\rho(E^*(\tau))\le\Tr(\rho-\tau)(L(\rho)-L(\tau))\le\tfrac{B^2}{a^3}\norm{\rho-\tau}_2^2 .
\end{gather*}
\end{lemma}
\begin{proof}
Let $A=E^*(\rho)$ and $C=E^*(\tau)$. By Lemma~\ref{lem:concave}, $2m\norm{A-C}_2^2\le[F_\rho(A)-F_\rho(C)]+[F_\tau(C)-F_\tau(A)]=\Tr(\rho-\tau)(\log A-\log C)$. By Lemma~\ref{lem:kkt} both matrices are at least $aI$, where the logarithm is Lipschitz with constant $1/a$ in $\norm\cdot_2$. This gives the first two bounds. The last one follows from $F_\tau(C)\ge F_\tau(A)$.
\end{proof}

\section{Proof of Theorem~\ref{thm:upper}}
\label{app:upper}

Choose finitely many unit vectors $\psi_i$ with weights $w_i>0$, $\sum_iw_i=1$, such that $\sum_iw_i(\ketbra{\psi_i})^{\otimes2}$ equals the average over the unitarily invariant distribution of unit vectors. They exist by Carath\'eodory's theorem, and for a qubit the six eigenvectors of the Pauli operators with equal weights are an example. Then $\{d\,w_i\ketbra{\psi_i}\}$ is a measurement. If outcome $i$ is mapped to the matrix $T_i=(d+1)\ketbra{\psi_i}-I$, then $\E_\rho T=\rho$ and $\norm{T_i}_2^2=d^2+d-1\le2d^2$.
Perform this measurement, with payoff one, in rounds $t=k^2$. These rounds cost at most $\sqrt n\log B$ in total.
In any other round $t\ge2$ there are $N_t=\lfloor\sqrt t\rfloor\ge\frac12\sqrt t$ exploration outcomes. Let $\bar\rho_t$ be the mean of the corresponding matrices $T$, let $\tilde\rho_t$ be the density matrix closest to it in $\norm\cdot_2$, let $\hat\rho_t=(1-\eta_t)\tilde\rho_t+\eta_tI/d$ with $\eta_t=t^{-1/4}$, and play $E^*(\hat\rho_t)$ in its eigenbasis. This strategy does not use $n$ or $a$.

Projection onto a convex set does not increase the distance to $\rho$, so $\E\norm{\tilde\rho_t-\rho}_2^2\le2d^2/N_t\le4d^2t^{-1/2}$ and
\[
\E\norm{\hat\rho_t-\rho}_2^2\le2\,\E\norm{\tilde\rho_t-\rho}_2^2+2\eta_t^2\le10\,d^2t^{-1/2}.
\]
If $\norm{\tilde\rho_t-\rho}_2\le a/2$, then $\hat\rho_t\succeq\frac a2I$ since $a\le1/d$, and Lemma~\ref{lem:lip} bounds the loss by $8B^2a^{-3}\norm{\hat\rho_t-\rho}_2^2$.
For the opposite event we use Theorem 3.5 of Ref.~\cite{pinelis1994optimum}, a Hoeffding inequality for sums of independent centred random vectors in a Hilbert space. As $\norm{T_i-\rho}_2\le2d$, and as the projection does not increase the distance to $\rho$, its probability is at most
\[
2\exp\Big(-\frac{a^2N_t}{32d^2}\Big)\le2e^{-y},\qquad y=\frac{a^2\sqrt t}{64d^2}.
\]
On it $\hat\rho_t\succeq(t^{-1/4}/d)I$, and Lemma~\ref{lem:kkt} bounds the loss by $\log B+\log d+\frac14\log t$. Here $\frac14\log t=\frac12\log y+\frac12\log(64d^2/a^2)$. Since $y\,e^{-y}(1+|\log y|)$ is bounded, this event contributes at most $C\,d^2a^{-2}\big[1+\log(Bd/a)\big]t^{-1/2}$ to the expected loss, with a universal constant $C$. Because $a\le1/d$ and $B\ge d$, the bracket is at most a constant times $B^2/a$.
So the expected loss in round $t$ is at most a universal constant times $d^2B^2a^{-3}t^{-1/2}$. Summation over $t\le n$, with $\log B\le B^2$ for the explorations, gives the claim.\qed

\section{Proof of Lemma~\ref{lem:info} and Proposition~\ref{prop:lower}}
\label{app:info}

We prove a slightly more general form of Eq.~\eqref{eq:info}: if $\rho'\succeq\frac a2I$ and $\rho'-\rho_0=\theta X+Y$ with $X$ hidden and $\norm Y_\infty\le M\theta^2$, then with $C_1=1/[a\,h(1+\delta/2B)]$
\begin{equation}
\KL(P_{\rho_0}\|P_{\rho'})\le\frac4a\left(5\norm X_\infty^2C_1\,\theta^2\,\ell_{\rho_0}(\act)+dM^2\theta^4\right).
\label{eq:infogen}
\end{equation}
For $Y=0$ the factor $4/a$ can be replaced by $2/a$; we keep the weaker constant.

\emph{Step 1: Eq.~\eqref{eq:key}.}
Let all $x_i>0$ and write $A=E^*(\rho_0)$, $E=E_{\act}$, $G=D\log[A](\rho_0)$ and
\[
T=\log A+D\log[A](E-A)-\sum_iM_i\log x_i .
\]
Concavity of the logarithm gives $\log E\preceq\log A+D\log[A](E-A)$, and operator Jensen gives $\sum_iM_i\log x_i\preceq\log E$, so $T\succeq0$.
By Lemma~\ref{lem:kkt}, $\Tr G(E-A)\le0$. Hence
\[
\ell_{\rho_0}(\act)\ge\ell_{\rho_0}(\act)+\Tr G(E-A)=\Tr\rho_0T\ge a\Tr T .
\]
Since $\Tr D\log[A](E-A)=\Tr A^{-1}E-d$ and $\sum_iM_i=I$, evaluating the trace in the eigenspaces of $A$ gives
$\Tr T=\sum_{i,\alpha}\Tr(P_\alpha M_i)\big(\log\lambda_\alpha+x_i/\lambda_\alpha-1-\log x_i\big)$, which is Eq.~\eqref{eq:key}.

\emph{Step 2: leakage.}
Each $x_i$ is closer than $\delta/2$ to at most one $\lambda_\alpha$. For all others $|x_i/\lambda_\alpha-1|\ge\delta/2B$, and $h(x_i/\lambda_\alpha)\ge h(1+\delta/2B)$, because $h$ is monotone on either side of one and $h(1-\eta)\ge h(1+\eta)$ for $0\le\eta<1$. Thus Eq.~\eqref{eq:key} yields
\begin{equation}
\sum_i\Big[\Tr M_i-\max_\alpha\Tr(P_\alpha M_i)\Big]\le C_1\,\ell_{\rho_0}(\act).
\label{eq:leak}
\end{equation}

\emph{Step 3: information.}
Split each $M_i$ into rank-one elements $w_j\ketbra{v_j}$ with $\norm{v_j}=1$ that keep the payoff of $M_i$. The loss is unchanged, the divergence does not decrease, and $\sum_jw_j=d$. The left side of Eq.~\eqref{eq:leak} does not increase under splitting, since a maximum of sums is at most the sum of maxima. Let $s_j=1-\max_\alpha\norm{P_\alpha v_j}^2$; Eq.~\eqref{eq:leak} for the split measurement reads $\sum_jw_js_j\le C_1\ell_{\rho_0}(\act)$. With the maximizing $\alpha$, $u=P_\alpha v_j$ and $r=v_j-u$, the hidden property gives $\bra uX\ket u=0$ and
$|\bra{v_j}X\ket{v_j}|\le\norm X_\infty(2\sqrt{s_j(1-s_j)}+s_j)\le\sqrt5\,\norm X_\infty\sqrt{s_j}$.
Using $\KL\le\chi^2$ and $\Tr\rho'\ketbra{v_j}\ge a/2$,
\[
\KL(P_{\rho_0}\|P_{\rho'})\le\frac2a\sum_jw_j\big(\theta\bra{v_j}X\ket{v_j}+\bra{v_j}Y\ket{v_j}\big)^2\le\frac4a\Big(5\norm X_\infty^2\theta^2\sum_jw_js_j+dM^2\theta^4\Big).
\]
If some $x_i=0$ the loss is infinite and the claim is trivial for $\theta X\neq0$; for $\theta X=0$ it follows from the last display.\qed

\begin{lemma}
\label{lem:two}
If $a>0$ and $\rho_\pm\succeq\frac a2I$, then $\ell_{\rho_+}(\act)+\ell_{\rho_-}(\act)\ge\frac{a}{8B^2}\norm{E^*(\rho_+)-E^*(\rho_-)}_2^2$ for every action.
\end{lemma}
\begin{proof}
By Lemmas~\ref{lem:basic} and~\ref{lem:concave} the left side is at least $\frac a{4B^2}\big(\norm{E_{\act}-E^*(\rho_+)}_2^2+\norm{E_{\act}-E^*(\rho_-)}_2^2\big)$. Use $\norm x^2+\norm y^2\ge\frac12\norm{x-y}^2$.
\end{proof}

\emph{Proof of Proposition~\ref{prop:lower}.}
Fix a strategy and let $P_0,P_\pm$ be the distributions of the history after $n$ rounds for $\rho_0,\rho_{\pm\theta}$. Given the history, the action has the same distribution in all three cases, so the chain rule and Eq.~\eqref{eq:infogen} give
$\KL(P_0\|P_\pm)\le C'\theta^2R_n(\rho_0)+C''n\theta^4$ with $C'=20\norm X_\infty^2C_1/a$ and $C''=4dM^2/a$.
If $R_n(\rho_0)\ge\sqrt n$ we are done. Otherwise, with $\theta=bn^{-1/4}$ and $b$ small, the right side is at most $1/8$. Pinsker's inequality gives $\TV(P_0,P_\pm)\le\frac14$, hence $\TV(P_+,P_-)\le\frac12$.
For nonnegative $f_\pm$ with $f_++f_-\ge\beta$ one has $\E_+f_++\E_-f_-\ge\beta(1-\TV(P_+,P_-))$. Applying this in every round with Lemma~\ref{lem:two},
\[
R_n(\rho_\theta)+R_n(\rho_{-\theta})\ge\frac n2\cdot\frac{a\kappa^2\theta^2}{8B^2}=\frac{a\kappa^2b^2}{16B^2}\sqrt n,
\]
and $c=\min\{1,a\kappa^2b^2/(32B^2)\}$ completes the proof.\qed

\section{Proof of Proposition~\ref{prop:rigid}}
\label{app:rigid}

\begin{lemma}
\label{lem:hess}
(i) $g$ is convex and belongs to $C^{1,1}_{\rm loc}(\cD)$, and $Dg(\rho)[Y]=\Tr L(\rho)Y$ for $\rho\in\cD$ and $Y\in\cH$. (ii) $L$ is differentiable almost everywhere, and at almost every point $\Tr X\,DL[Y]=\Tr DL[X]\,Y$ for all $X,Y\in\cH$.
\end{lemma}
\begin{proof}
(i) $g$ is a supremum of linear functions of $\rho$. Optimality at $\rho$ and at $\rho+Y$ gives $\Tr L(\rho)Y\le g(\rho+Y)-g(\rho)\le\Tr L(\rho+Y)Y$, and $L$ is locally Lipschitz by Lemma~\ref{lem:lip}.
(ii) Differentiability is Rademacher's theorem. For a basis $\{X_j\}$ of $\cH$ the functions $b_j=\Tr LX_j=\partial_jg$ are locally Lipschitz, so their weak derivatives agree almost everywhere with the classical ones, and mixed weak derivatives commute: $\partial_ib_j=\partial_jb_i$.
\end{proof}

At a point where Lemma~\ref{lem:hess}(ii) and the hypothesis hold, let $X$ be hidden and $Y\in\cH$. Then $\Tr X\,DL[Y]=\Tr DL[X]\,Y=0$. For $\alpha\ne\beta$ and any matrix $Z$, $X=P_\alpha ZP_\beta+P_\beta Z^\dagger P_\alpha$ is hidden, so $P_\alpha DL[Y]P_\beta=0$.
Because the number of distinct eigenvalues is constant and $L$ is continuous, the gaps are locally bounded below. Locally each eigenvalue is separated from the others by a fixed contour, so the projections $P_\alpha$, ordered by eigenvalue, are locally Lipschitz. At points of differentiability, with $L=\sum_\alpha\ell_\alpha P_\alpha$,
\[
DP_\alpha[Y]=\sum_{\beta\ne\alpha}\frac{P_\beta DL[Y]P_\alpha+P_\alpha DL[Y]P_\beta}{\ell_\alpha-\ell_\beta}=0 ,
\]
which also holds for degenerate eigenvalues, as follows from the Riesz formula for $P_\alpha$. A locally Lipschitz function on a connected open set whose weak gradient vanishes is constant.\qed

\section{Proof of Theorem~\ref{thm:class}}
\label{app:class}

\begin{lemma}
\label{lem:null}
Let $\rho\in\cD$. (i) $g(\rho)=0$ if and only if $\rho\in S$, and then $E^*(\rho)=I$; if $\rho\notin S$, $E^*(\rho)$ is not a multiple of $I$. (ii) If $E^*$ is constant on a nonempty open set $V\subset\cD$, then $V\subset S$.
\end{lemma}
\begin{proof}
(i) If $\rho\in S$, then $F_\rho(E)\le\log\Tr\rho E\le0=F_\rho(I)$ for $E\in\cE$. If $g(\rho)=0$, then $E^*(\rho)=I$ by uniqueness and $\rho=D\log[I](\rho)\in S$ by Lemma~\ref{lem:kkt}. If $E^*(\rho)=xI$, then $x\le1$ by legality, so $g(\rho)=\log x\le0$ and $\rho\in S$.
(ii) Let $E^*=E$ on $V$. Since $D\log[E](\rho)\in S$ has unit trace, $\Tr\rho E^{-1}=1$, that is $\Tr\rho(E^{-1}-I)=0$ for all $\rho\in V$. As $V$ is open among the Hermitian matrices of unit trace, $E^{-1}-I$ is a multiple $xI$ of the identity, and $x=x\Tr\rho=0$. So $E=I$, and (i) applies.
\end{proof}

\begin{lemma}
\label{lem:logup}
Let $K\subset\cD$ be convex and compact and let $\{P_\alpha\}$ be nonzero orthogonal projections with $\sum_\alpha P_\alpha=I$ and $E^*(\rho)\in\spn\{P_\alpha\}$ for all $\rho\in K$. Then $\RR_n(K)\le C_K(1+\log n)$.
\end{lemma}
\begin{proof}
Let $\rho\succeq aI$ on $K$, $p_\alpha(\rho)=\Tr P_\alpha\rho$ and $L=\sum_\alpha z_\alpha P_\alpha$. For $E\in\spn\{P_\alpha\}$ the value $F_\rho(E)$ depends on $\rho$ only through $p(\rho)$. If $p(\rho)=p(\tau)$, then $F_\rho(E^*(\tau))=F_\tau(E^*(\tau))\ge F_\tau(E^*(\rho))=F_\rho(E^*(\rho))$, and uniqueness gives $E^*(\rho)=E^*(\tau)$. So $z$ is a function on $Q=p(K)$.
For $p=p(\rho)$, $q=p(\tau)$ the proof of Lemma~\ref{lem:lip} gives $2m\norm{E^*(\rho)-E^*(\tau)}_2^2\le\langle p-q,z(p)-z(q)\rangle$ and $|z(p)-z(q)|\le\frac1a\norm{E^*(\rho)-E^*(\tau)}_2$. Hence $z$ is Lipschitz, and playing $E^*(\tau)$ on $\rho$ costs at most $|p-q|^2/(2ma^2)$.
Measure $\{P_\alpha\}$ in every round, with payoff one in the first. In round $t\ge2$ let $\hat p_t$ be the projection onto $Q$ of the vector of outcome frequencies and play $\sum_\alpha e^{z_\alpha(\hat p_t)}P_\alpha$. The mean squared error is at most $1/(t-1)$, and the regret is at most $\log B+(1+\log n)/(2ma^2)$.
\end{proof}

\begin{lemma}
\label{lem:loglow}
Let $K\subset\cD$ be convex and compact and let $E^*$ not be constant on $K$. Then $\RR_n(K)\ge c_K\log n$ for large $n$.
\end{lemma}
\begin{proof}
Choose $\rho_0,\rho_1\in K$ with $E^*(\rho_0)\ne E^*(\rho_1)$ and let $\rho_s=(1-s)\rho_0+s\rho_1$ and $f(s)=g(\rho_s)$, which is convex and $C^1$ by Lemma~\ref{lem:hess}. It is not affine: otherwise the affine function $s\mapsto F_{\rho_s}(E^*(\rho_{1/2}))\le f(s)$, which touches $f$ at $s=\frac12$, would equal $f$, and $E^*(\rho_{1/2})$ would be optimal at both ends. So $f'(v)>f'(u)$ for some $0<u<v<1$.
The expected log-payoff of a fixed action with finite loss is affine in $s$, so
$\ell_{\rho_{s+h}}(\act)+\ell_{\rho_{s-h}}(\act)\ge\Delta_hf(s):=f(s+h)+f(s-h)-2f(s)\ge0$; for infinite loss this is trivial.
All $\rho_s$ satisfy $\rho_s\succeq aI$ for some $a>0$, so $\KL(P_{\rho_{s+h}}\|P_{\rho_{s-h}})\le\chi^2\le\frac{4d}a\norm{\rho_1-\rho_0}_\infty^2h^2$ for one round of any measurement. With $h_t=ct^{-1/2}$ and small $c$, the histories of $t-1$ rounds at $s\pm h_t$ have total variation distance at most $\frac12$. If $r_t(s)$ is the expected loss in round $t$ for $\rho_s$, which is nonnegative and, because the likelihood ratios of the histories are continuous in $s$, measurable by Tonelli's theorem, then $r_t(s+h_t)+r_t(s-h_t)\ge\frac12\Delta_{h_t}f(s)$. Integration over $[u,v]$ gives, for large $t$,
\[
\int_0^1r_t(s)\,ds\ge\frac14\int_u^v\Delta_{h_t}f(s)\,ds=\frac{h_t^2}4\big[f'(v)-f'(u)\big]+o(h_t^2)\ge\frac{c'}t ,
\]
where the equality uses $\int_u^v\Delta_hf=\int_0^h[f(v+x)-f(v-x)]dx-\int_0^h[f(u+x)-f(u-x)]dx$. Finally $\sup_KR_n\ge\int_0^1R_n(\rho_s)ds\ge c''\log n$.
\end{proof}

\emph{Regular sets are dense.} By continuity of $E^*$ the number of distinct eigenvalues is lower semicontinuous with values in $\{1,\dots,d\}$. In any nonempty open set choose a point where it is maximal; it is constant on a ball around this point.

\begin{lemma}
\label{lem:push}
Let $V_s\subset V_{2s}\subset\cD$ be concentric open balls of radii $s$ and $2s$, let $X:V_{2s}\to\cH$ be bounded and Lipschitz, and let $f:V_{2s}\to[0,\infty]$ be Borel. If $|\theta|$ is small enough, depending only on $s$, $d$ and $X$, then $\int_Af(\rho+\theta X(\rho))\,d\rho\le2\int_{V_{2s}}f(\rho)\,d\rho$ for every Borel $A\subset V_s$.
\end{lemma}
\begin{proof}
If $\Lambda$ is a Lipschitz constant of $X$ and $|\theta|\Lambda<1$, the map $T(\rho)=\rho+\theta X(\rho)$ is injective and bi-Lipschitz, with $|\det DT|\ge(1-|\theta|\Lambda)^{d^2-1}$ almost everywhere, and it maps $V_s$ into $V_{2s}$ if $|\theta|\sup\norm X_2<s$. For small $|\theta|$ the determinant is at least $\frac12$, and the area formula gives the claim.
\end{proof}

\begin{lemma}
\label{lem:sqrt}
Let $U$ be regular and let some eigenprojection of $E^*$ not be constant on $U$. Then there are a ball $V\subset U$ and $c>0$ with $\int_VR_n^\pi(\rho)\,d\rho\ge c\sqrt n$ for every strategy $\pi$ and all large $n$.
\end{lemma}
\begin{proof}
The eigenprojections $P_\alpha(\rho)$ are locally Lipschitz on $U$. For a Hermitian matrix $Z$ let $X_Z(\rho)=\sum_{\alpha\ne\beta}P_\alpha(\rho)ZP_\beta(\rho)$. It is locally Lipschitz and hidden at $\rho$, and if $Z$ runs over a basis of the Hermitian matrices, the $X_Z(\rho)$ span the hidden perturbations at $\rho$. By Lemma~\ref{lem:hess} and Proposition~\ref{prop:rigid} the set of points $\rho\in U$ at which $L$ is differentiable and $DL(\rho)[X_Z(\rho)]\ne0$ for some $Z$ in the basis has positive measure. Hence there are one $Z$ and a ball $V_s$, whose concentric ball $V_{2s}$ has closure in $U$, such that these points for this $Z$ form a subset $G\subset V_s$ of positive measure.
For large $j$ let $G_j$ be the set of $\rho\in V_s$ with
\[
\norm{E^*(\rho+\theta X_Z(\rho))-E^*(\rho-\theta X_Z(\rho))}_2\ge|\theta|/j\quad\text{for all }|\theta|\le1/j .
\]
$G_j$ is relatively closed and increases with $j$. If $\rho\in G$, then $L(\rho+\theta X_Z)-L(\rho-\theta X_Z)=2\theta DL(\rho)[X_Z]+o(\theta)$, and since the logarithm is Lipschitz on matrices bounded below, $\rho\in G_j$ for some $j$. So some $G_j$ has positive measure.
On $V_{2s}$ the states are bounded below by some $aI$, the gaps between distinct eigenvalues of $E^*$ are bounded below, and $X_Z$ is bounded. In particular $X_Z\ne0$ on $G_j$, so $E^*$ has at least two distinct eigenvalues there. The proof of Proposition~\ref{prop:lower} therefore gives common constants $b,c_0,n_0$ with
\[
R_n(\rho)+R_n(\rho+\theta X_Z(\rho))+R_n(\rho-\theta X_Z(\rho))\ge c_0\sqrt n,\qquad\theta=bn^{-1/4},
\]
for all $\rho\in G_j$, $n\ge n_0$ and all strategies. Integration over $G_j$ and Lemma~\ref{lem:push} give $5\int_{V_{2s}}R_n\ge c_0|G_j|\sqrt n$ for large $n$.
\end{proof}

\emph{Proof of Theorem~\ref{thm:class}.}
(a) is Lemma~\ref{lem:null}(i), playing $E=I$.
(b) Commuting Hermitian matrices are simultaneously diagonalizable, so there are orthogonal projections $\{P_\alpha\}$ with $E^*(\rho)\in\spn\{P_\alpha\}$ for all $\rho\in K$, and Lemma~\ref{lem:logup} gives the upper bound. If $E^*$ were constant on $K$, the interior of $K$ would lie in $S$ by Lemma~\ref{lem:null}(ii), and so would $K$, which is the closure of its interior. Hence Lemma~\ref{lem:loglow} gives the lower bound.
(c) The average over $K$ is at most the supremum over $K$, so the upper bounds follow from Theorem~\ref{thm:upper}. Since the regret is nonnegative, Lemma~\ref{lem:sqrt} gives the lower bound for the average, and hence for the supremum.

Now let $K$ be convex with regular interior. If all eigenprojections are constant on the interior, the operators $E^*(\rho)$ commute there and, by continuity, on $K$, so (a) or (b) applies. Otherwise (c) applies with the interior as regular set. In this case the bets do not all commute: commuting bets would lie in the span of fixed projections $\{P_\alpha\}$, and an eigenprojection of $E^*$ on the interior, being continuous and a sum of some of the $P_\alpha$, would be constant. In particular $K\not\subset S$, so the cases exclude each other.\qed

\section{Proofs of Propositions~\ref{prop:coarse}--\ref{prop:wedge} and of the corollaries}
\label{app:cor}

\emph{Proposition~\ref{prop:coarse}.}
$S_Q$ is convex and compact, and it contains a full-rank state, namely $\sum_\alpha q_\alpha P_\alpha/\Tr P_\alpha$ for $q\in Q$ with positive entries. As $p$ has positive entries, $q^*$ exists, is unique and has positive entries, and first-order optimality gives $\sum_\alpha p_\alpha q_\alpha/q^*_\alpha\le1$ for $q\in Q$. So $A=\sum_\alpha\lambda_\alpha P_\alpha$ with $\lambda_\alpha=p_\alpha/q^*_\alpha$ is legal.
Let $G=D\log[A](\rho)=\sum_{\alpha\beta}\Lambda_{\alpha\beta}P_\alpha\rho P_\beta$, where $\Lambda_{\alpha\beta}=(\log\lambda_\alpha-\log\lambda_\beta)/(\lambda_\alpha-\lambda_\beta)$ if $\lambda_\alpha\ne\lambda_\beta$ and $\Lambda_{\alpha\beta}=1/\lambda_\alpha$ if $\lambda_\alpha=\lambda_\beta$. Then $G=\int_0^\infty(A+s)^{-1}\rho(A+s)^{-1}ds\succeq0$ and $\Tr P_\alpha G=p_\alpha/\lambda_\alpha=q^*_\alpha$, so $\Tr G=1$ and $G\in S_Q$. Hence $\Tr G(E-A)\le1-\Tr\rho=0$ for every legal $E$, and $A=E^*(\rho)$ by strict concavity. All these operators commute, and Theorem~\ref{thm:class}(b) applies.\qed

\emph{Proposition~\ref{prop:visible}.}
Here $E^*(\rho_s)=2\rho_s$ is not constant on the convex compact set $K\subset\cD$, so the lower bound is Lemma~\ref{lem:loglow}.
For the upper bound let $\hat s_t\in[s_-,s_+]$ be determined by the first $t-1$ outcomes and measure along $(b,0,\hat s_t)$ with outcome $y_t=\pm1$, playing $2\rho_{\hat s_t}$. Then
\[
\E[y_t\mid H_{t-1}]=\frac{b^2+s\hat s_t}{(b^2+\hat s_t^2)^{1/2}},\qquad
z_t:=\frac{y_t(b^2+\hat s_t^2)^{1/2}-b^2}{\hat s_t}
\]
satisfies $\E[z_t\mid H_{t-1}]=s$, and $|z_t|$ is bounded because $\hat s_t\ge s_->0$. Take $\hat s_1=s_-$ and let $\hat s_{t+1}$ be the projection of $\frac1t\sum_{i\le t}z_i$ onto $[s_-,s_+]$. The differences $z_i-s$ are bounded martingale differences, so $\E(\hat s_{t+1}-s)^2\le C/t$. By Lemma~\ref{lem:lip} the loss in round $t$ is at most $C'(\hat s_t-s)^2$, and summation gives $O(\log n)$.\qed

\emph{Proposition~\ref{prop:wedge}.}
The strategy keeps exploring both axes. If their means are well separated, the probabilities of selecting the wrong axis in exploitation rounds are summable; if they are close, both lie safely inside the null region.
Let $m_i=\mathbf n_i\cdot\mathbf r$. If $m_1,m_2\ge r_0$ for some $|\mathbf r|\le1$, then $2r_0\le|\mathbf n_1+\mathbf n_2|=(2+2\mathbf n_1\cdot\mathbf n_2)^{1/2}<2r_0$, a contradiction. By compactness there is $\gamma>0$ with $\min(m_1,m_2)\le r_0-4\gamma$ for all states.

\emph{Optimal bets.} Let $S_i\supset S$ be the set of states with $m_i\le r_0$, which is of the form in Proposition~\ref{prop:coarse}, and let $A_i(m)$ be the corresponding optimal bet for $m_i=m$: $A_i(m)=I$ for $m\le r_0$, and for $m>r_0$ it has eigenvalues $\frac{1\pm m}{1\pm r_0}$ along $\pm\mathbf n_i$. If $m_i>r_0$, then $A_i(m_i)$ is legal for $S$. The state $G=D\log[A_i(m_i)](\rho)$ has $\mathbf n_i$-component $r_0$, so its other component is less than $r_0$ and $G\in S$. As before, $E^*(\rho)=A_i(m_i)$. A convex compact $K$ with nonempty interior that contains states of both kinds exists because both regions contain full-rank states, and the corresponding bets do not commute because $\mathbf n_1,\mathbf n_2$ are linearly independent.

\emph{Strategy.} Let $\rho\succeq aI$ on $K$, so $|m_i|\le1-2a$, where we may take $a$ so small that $r_0<1-2a$. With a constant $C_0\ge2$, a round $t$ is an exploration round if fewer than $C_0(1+\log t)$ exploration rounds have occurred; it measures $\mathbf n_1$ and $\mathbf n_2$ in turn with payoff one. In any other round let $i$ be the index with the larger exploration average, measure $\mathbf n_i$ and play $A_i(\hat m_i)$, where $\hat m_i$ is the average of all previous outcomes of $\mathbf n_i$, clipped to $[-1+2a,1-2a]$. All losses are bounded, and explorations cost $O(\log n)$.

If $E^*(\rho)=A_i(m_i)$, then playing $A_i(\hat m)$ costs at most $C(\hat m-m_i)^2$: for $m_i,\hat m>r_0$ the loss is the relative entropy between the outcome distributions with means $m_i$ and $\hat m$; if $\hat m\le r_0<m_i$ it is the one between means $m_i$ and $r_0$, and if $m_i\le r_0<\hat m$ it is at most the one between means $m_i$ and $\hat m$; if both are at most $r_0$ it vanishes.

Call an exploitation round $t$ good if both exploration averages are within $\gamma$ of $m_1,m_2$. For $C_0$ large enough, Hoeffding's inequality bounds the probability that it is not good by $C't^{-2}$, which contributes $O(1)$ to the regret.

\emph{Case $|m_1-m_2|>2\gamma$.} In good rounds the chosen index $i$ is the one with the larger mean, the other mean is at most $r_0-4\gamma$, and hence $E^*(\rho)=A_i(m_i)$. The expected number of exploitation rounds that are not good is bounded, so by Markov's inequality, with probability at least $1-C'/t$, the axis $\mathbf n_i$ has been measured at least $t/4$ times before round $t$, for large $t$. Couple the outcomes along each axis to an infinite sequence of independent outcomes with the corresponding mean, whose next entry is revealed whenever that axis is measured. The averages $\bar m_N$ of the first $N$ entries for axis $i$ form a reverse martingale, and Doob's $L^2$ inequality gives $\E\sup_{N\ge t/4}(\bar m_N-m_i)^2\le16/t$, however the number of measurements was selected. Clipping does not increase the error. So the expected loss in each exploitation round $t$ is $O(1/t)$.

\emph{Case $|m_1-m_2|\le2\gamma$.} Then both means are at most $r_0-2\gamma$, so $\rho\in S$, explorations cost nothing, and a loss occurs in an exploitation round only if $\hat m_i>r_0\ge m_i+2\gamma$. As each axis has been measured at least $\frac12C_0(1+\log t)-1$ times, Hoeffding's inequality and a union bound over both sequences and all larger numbers of measurements show that this has probability at most $C't^{-2}$ for $C_0$ large enough.

All constants are uniform over $\rho\in K$. Adding the cost of the explorations gives $\sup_{\rho\in K}R_n(\rho)=O(\log n)$. If $K$ is convex and contains states from both regions, $E^*$ is not constant on $K$, and Lemma~\ref{lem:loglow} gives the matching lower bound.\qed

\emph{Corollary~\ref{cor:simple}.}
Let $U$ be a regular subset of the interior of $K$. By Lemma~\ref{lem:kkt}, $D\log[E^*(\rho)](\rho)=\sigma$, that is $\rho=D\exp[L(\rho)](\sigma)$. If the eigenprojections were constant on $U$, then $U$ would be contained in the image of the smooth map $\mathbb R^k\ni z\mapsto D\exp[\sum_\alpha z_\alpha P_\alpha](\sigma)$. Since $k\le d<d^2-1$, this image has zero $(d^2-1)$-dimensional Hausdorff measure and cannot contain an open set of states. Theorem~\ref{thm:class}(c) applies.\qed

\emph{Corollary~\ref{cor:sym}.}
The generators of the representation are the Hermitian $\Gamma$ for which $e^{is\Gamma}$, $s\in\mathbb R$, lies in the represented group. They form a finite-dimensional real vector space, and the $e^{is\Gamma}$ generate the represented group because it is connected.

\begin{lemma}
\label{lem:comm}
Let $a>0$, $\rho\in\cD$ with $\rho\succeq aI$, and $\Gamma=\Gamma^\dagger$. Put $X=i[\Gamma,L(\rho)]$ and let $\theta\in\mathbb R$ satisfy $\rho+\theta X\succeq\frac a2I$. Then $P_\alpha XP_\alpha=0$ for the projection $P_\alpha$ onto each eigenspace of $E^*(\rho)$, including the case $E^*(\rho)=I$, and for every action
\[
\KL(P_\rho\|P_{\rho+\theta X})\le\frac{16B\norm\Gamma_\infty^2}{a^3}\,\theta^2\,\ell_\rho(\act).
\]
\end{lemma}
\begin{proof}
With $L=L(\rho)=\sum_\alpha\ell_\alpha P_\alpha$, $P_\alpha[\Gamma,L]P_\alpha=0$. If some $x_i=0$ the loss is infinite. Otherwise let $z_i=\log\min\{B,\max\{a,x_i\}\}$. The eigenvalues $\lambda_\alpha=e^{\ell_\alpha}$ of $E^*(\rho)$ lie in $[a,B]$ by Lemma~\ref{lem:kkt}, so replacing $x_i$ by $e^{z_i}$ does not increase $h(x_i/\lambda_\alpha)$, and $e^t-1-t\ge\frac a{2B}t^2$ for $t\ge\log(a/B)$ gives $h(x_i/\lambda_\alpha)\ge\frac a{2B}(z_i-\ell_\alpha)^2$. Eq.~\eqref{eq:key} becomes
\[
\ell_\rho(\act)\ge\frac{a^2}{2B}\sum_i\Tr M_i(L-z_iI)^2 .
\]
Since $X=i[\Gamma,L-z_iI]$, the Cauchy--Schwarz inequality gives $(\Tr M_iX)^2\le4\norm\Gamma_\infty^2\,\Tr M_i\,\Tr M_i(L-z_iI)^2$. With $\KL\le\chi^2$ and $\Tr(\rho+\theta X)M_i\ge\frac a2\Tr M_i$ the claim follows.
\end{proof}

Unlike Eq.~\eqref{eq:info}, this bound does not involve the gap between eigenvalues of $E^*(\rho)$.

\begin{lemma}
\label{lem:three}
Let $S$ be as in Corollary~\ref{cor:sym} and $\rho_1\in\cD\setminus S$. There are a generator $\Gamma$, an open ball $V\subset\cD\setminus S$ around $\rho_1$, constants $b,c>0$ and an integer $n_0\ge1$ such that $X(\rho)=i[\Gamma,L(\rho)]$ is bounded, Lipschitz and nonzero on $V$, and for every $\rho\in V$, $n\ge n_0$ and every strategy, with $\theta=bn^{-1/4}$,
\[
\max\{R_n(\rho),R_n(\rho+\theta X(\rho)),R_n(\rho-\theta X(\rho))\}\ge c\sqrt n .
\]
\end{lemma}
\begin{proof}
By Lemma~\ref{lem:null}, $L(\rho_1)$ is not a multiple of $I$. If it commuted with all generators, it would commute with the represented group. So $i[\Gamma,L(\rho_1)]\ne0$ for some $\Gamma$, and by continuity $\norm{X(\rho)}_2$ is bounded below on a ball $V$, on which we may also assume $\rho\succeq aI$, and that $L$, and hence $X$, is bounded and Lipschitz on a neighbourhood of its closure.

Invariance of $S$ implies $g(u\rho u^\dagger)=g(\rho)$. By Lemma~\ref{lem:hess}(i), differentiation of $s\mapsto g(e^{is\Gamma}\rho'e^{-is\Gamma})$ at $s=0$ gives
\begin{equation}
\Tr L(\rho')\,i[\Gamma,\rho']=0\qquad\text{for every }\rho'\in\cD .
\label{eq:orbit}
\end{equation}
Let $\rho\in V$, $X=X(\rho)$, $Y=i[\Gamma,\rho]$ and $L_\pm=L(\rho\pm\theta X)$. Subtracting Eq.~\eqref{eq:orbit} at $\rho'=\rho-\theta X$ from the one at $\rho'=\rho+\theta X$ gives
\[
\Tr(L_+-L_-)Y=-\theta\,\Tr(L_++L_-)\,i[\Gamma,X] .
\]
By cyclicity $\Tr L(\rho)\,i[\Gamma,X]=-\norm X_2^2$, so the right side is $2\theta\norm X_2^2+O(\theta^2)$ for $\theta\downarrow0$, uniformly on $V$. Hence $Y\ne0$, and $\norm{L_+-L_-}_2\ge\theta\norm X_2^2/\norm Y_2$ for small $\theta>0$. The matrices $E^*(\rho\pm\theta X)$ are at least $\frac a2I$, where the logarithm has Lipschitz constant $2/a$, so $\norm{E^*(\rho+\theta X)-E^*(\rho-\theta X)}_2\ge\kappa\theta$ with $\kappa=\inf_Va\norm X_2^2/(2\norm Y_2)>0$.
Now the proof of Proposition~\ref{prop:lower} applies with Lemma~\ref{lem:comm} in place of Eq.~\eqref{eq:infogen}, that is with $C'=16B\norm\Gamma_\infty^2/a^3$ and $C''=0$, and with constants that are uniform on $V$.
\end{proof}

(i) is Lemma~\ref{lem:three} at $\rho=\rho_1=\rho_0$.

(ii) The upper bounds are Theorem~\ref{thm:upper}. As $S$ is closed, the interior of $K$ contains a ball $V_{2s}\subset K\setminus S$ inside a ball as in Lemma~\ref{lem:three}. Integrating the sum of the three regrets over $V_s$ and using Lemma~\ref{lem:push} gives $5\int_KR_n\ge c|V_s|\sqrt n$ for large $n$ and every strategy. If $K$ is convex with nonempty interior and $K\not\subset S$, its interior is not contained in $S$, because $K$ is the closure of its interior; if $K\subset S$, play $E=I$.

(iii) Cover $\cD\setminus S$ by countably many balls $V^{(m)}$ as in Lemma~\ref{lem:three}, with $X_m$ and constants $b_m,c_m,n_m$, and let $c(\rho)=c_m$ for the first ball that contains $\rho$. It suffices to show for every $m$ and rational $q<c_m$ that $A=\{\rho\in V^{(m)}:\limsup_nR_n^{\pi_n}(\rho)/\sqrt n<q\}$ is a null set. Otherwise $A_N=\{\rho\in V^{(m)}:R_n^{\pi_n}(\rho)\le q\sqrt n\text{ for all }n\ge N\}$ has positive measure for some $N$. Let $\rho_1$ be a density point of $A_N$ and choose $s$ with $V_{2s}\subset V^{(m)}$, for balls around $\rho_1$, such that $|V_{2s}\setminus A_N|<\frac15|V_s|$. By Lemma~\ref{lem:push}, applied to the indicator function of $V_{2s}\setminus A_N$, for large $n$ the states $\rho\in V_s$ for which $\rho$, $\rho+\theta X_m(\rho)$ or $\rho-\theta X_m(\rho)$ is not in $A_N$, where $\theta=b_mn^{-1/4}$, have total measure at most $5|V_{2s}\setminus A_N|<|V_s|$. So for some $\rho\in V_s$ all three regrets are at most $q\sqrt n$, which contradicts Lemma~\ref{lem:three}.

The (fully) separable states contain the maximally mixed state and are invariant under local unitaries, which form a connected group whose commutant is trivial.\qed

\emph{Isotropic states.}
Let $A=2FP+2(1-F)(I-P)$. Separable $\sigma$ satisfy $\Tr\sigma P\le\frac12$, so $\Tr\sigma A\le1$. As $A$ commutes with $\rho_{F,P}$, $D\log[A](\rho_{F,P})=\frac12P+\frac16(I-P)=:\sigma_*$. This state is separable, because it is the average of a product state with overlap $\frac12$ with $P$ over the local unitaries that leave $P$ invariant, and $\Tr\sigma_*A=1$. Hence $\Tr D\log[A](\rho_{F,P})(E-A)\le0$ for all $E\in\cE$, and $A=E^*(\rho_{F,P})$ by strict concavity.
For known $P$ use Lemmas~\ref{lem:logup} and~\ref{lem:loglow}, which do not require $K$ to be open.
For unknown $P$ take a smooth curve $P_\theta=U_\theta PU_\theta^\dagger$ of local unitaries with $\dot P_0\ne0$. From $P_\theta^2=P_\theta$ we get $P\dot P_0P=(I-P)\dot P_0(I-P)=0$, so $X=\frac{4F-1}3\dot P_0$ is hidden, and $E^*(\rho_\theta)-E^*(\rho_{-\theta})=(4F-2)(P_\theta-P_{-\theta})$. Proposition~\ref{prop:lower} and Theorem~\ref{thm:upper} apply. This argument does not require the isotropic states to lie in a regular set.

\emph{Local measurements.}
Let $P$ be known and $p_F=(1+2F)/3$. Separable $\sigma$ satisfy $\Tr\Omega\sigma\le\frac23$. Paying $\frac32p_F$ if the test $\Omega$ is passed and $3(1-p_F)$ otherwise is legal, because the expected payoff $3(1-p_F)+(\frac92p_F-3)\Tr\Omega\sigma$ is nondecreasing in $\Tr\Omega\sigma$ for $p_F\ge\frac23$ and equals one at $\frac23$. Its expected logarithm for $\rho_{F,P}$ is $g_{\rm loc}(F)$.
For the converse, local operations and classical communication give measurements with positive partial transposes. For isotropic states the element $M_i$ matters only through $a_i=\Tr PM_i$ and $b_i=\Tr(I-P)M_i/3$, and averaging over the local unitaries that leave $P$ invariant shows that $a_iP+b_i(I-P)$ has a positive partial transpose. As the partial transpose of $P$ has the eigenvalues $\pm\frac12$, this means $a_i\le3b_i$. So $a_iP+b_i(I-P)=a_i\Omega+(b_i-\frac{a_i}3)(I-P)$ is a nonnegative combination of $\Omega$ and $I-\Omega=\frac23(I-P)$, that is, the outcome can be simulated from the test $\Omega$ and private randomness. This holds in every round of an adaptive strategy.
In particular no local measurement has a larger relative entropy between $\rho_{F,P}$ and $\rho_{1/2,P}\in S$ than $\Omega$, and for a statistic that satisfies Eq.~\eqref{eq:iidvalid} the problem with unknown $F\in[F_-,F_+]$ is at least as hard as a Bernoulli problem with success probability $p_F$ and the null value $\frac23$. The regret is then at least of order $\log n$, by the argument for the logarithmic lower bound in Appendix~\ref{app:eprocess}, since the optimal bet $(\frac32p_F,3(1-p_F))$ is affine in $F$ and the null state is the same for all $F$. The upper bound follows by predicting the outcomes of $\Omega$ with $p_F$ estimated within the known interval, as in Lemma~\ref{lem:logup}.\qed

\section{Proof of Theorem~\ref{thm:iidevidence}}
\label{app:eprocess}

Let $Z_n$ satisfy Eq.~\eqref{eq:iidvalid} and put $R_n^{\pi,Z}(\rho)=n\,g(\rho)-\E_\rho\log Z_n$.

\emph{Reduction to a loss of the measurement.}
Write $A=E^*(\rho)$, $L=\log A$ and $\sigma_\rho=D\log[A](\rho)$. By Lemma~\ref{lem:kkt} and Appendix~\ref{app:bet}, $\sigma_\rho\in S$ and $D_M(\rho\|\sigma_\rho)=g(\rho)$. For a measurement $M=\{M_i\}$ let $M(\rho)$ be its outcome distribution and
\[
\ell'_\rho(M)=g(\rho)-\KL(M(\rho)\|M(\sigma_\rho))\ge0 .
\]
Let $P$ and $Q$ be the laws of the history for $\rho$ and $\sigma_\rho$. If $\rho\succeq aI$, then $\sigma_\rho\succeq aA^{-1}\succeq(a/B)I$. The kernels of the private randomness and of the choice of the measurement are the same under both laws, so $\omega=dP/dQ$ is the product of the likelihood ratios of the outcomes and $0<\omega\le(B/a)^n$. Hence $\E_P(\log Z_n)^+\le\E_PZ_n\le(B/a)^n$. If $P(Z_n=0)>0$ the regret is infinite. Otherwise Jensen's inequality and Eq.~\eqref{eq:iidvalid} give
\[
\E_P\log Z_n=\KL(P\|Q)+\E_P\log(Z_n/\omega)\le\KL(P\|Q)+\log\E_QZ_n\le\KL(P\|Q),
\]
and the chain rule for $\KL(P\|Q)$ yields
\begin{equation}
R_n^{\pi,Z}(\rho)\ge\widetilde R_n(\rho):=\E_\rho\sum_{t\le n}\ell'_\rho(M_t)\ge0 .
\label{eq:measreg}
\end{equation}
This is Eq.~\eqref{eq:mainloss}. In particular $\E_\rho\log Z_n\le n\,g(\rho)$, with equality if $E^*(\rho)$ is played in every round. Both regrets are Borel functions of $\rho$, since $\rho\mapsto\sigma_\rho$ is continuous, the kernels are jointly measurable, and the two parts of $\log Z_n$ can be integrated separately.

\emph{Information.}
Pay $x_i=\Tr\rho M_i/\Tr\sigma_\rho M_i$. These payoffs are legal for the simple null hypothesis $\{\sigma_\rho\}$, though not necessarily for $S$. For $\{\sigma_\rho\}$ the optimal bet is still $A$, by its first-order condition, the growth rate is still $g(\rho)$, and the loss is $\ell'_\rho(M)$. The proof of Eq.~\eqref{eq:key} uses only $\Tr\sigma_\rho(E_{\act}-A)\le0$ and $\rho\succeq aI$, and $aI\preceq A\preceq BI$ holds with the original $B$. As in Lemma~\ref{lem:comm},
\begin{equation}
\ell'_\rho(M)\ge\frac{a^2}{2B}\sum_i\Tr M_i(L-z_iI)^2,\qquad z_i=\log\min\{B,\max\{a,x_i\}\} .
\label{eq:measquad}
\end{equation}
Let $X=i[\Gamma,L]$ and $\rho'=\rho+\theta X+Y\succeq\frac a2I$ with $\norm Y_\infty\le M_0\theta^2$. The Cauchy--Schwarz argument of Lemma~\ref{lem:comm} and $(u+v)^2\le2u^2+2v^2$ give
\begin{equation}
\KL(M(\rho)\|M(\rho'))\le\frac{32B\norm\Gamma_\infty^2}{a^3}\,\theta^2\ell'_\rho(M)+\frac{4dM_0^2}a\,\theta^4 .
\label{eq:measinfo}
\end{equation}

\emph{Two states and one measurement.}
Let $\rho_\theta$, $X$ and $\kappa$ be as in Proposition~\ref{prop:lower}, and write $\rho_\pm=\rho_{\pm\theta}$, $L_\pm=L(\rho_\pm)$, $L_0=L(\rho_0)=\sum_\alpha\ell_\alpha P_\alpha$ and $\Delta=L_+-L_-$. A hidden perturbation is a commutator:
\[
X=i[\Gamma,L_0],\qquad\Gamma=-i\sum_{\alpha\ne\beta}\frac{P_\alpha XP_\beta}{\ell_\beta-\ell_\alpha}=\Gamma^\dagger,\qquad\norm\Gamma_\infty\le\frac{\norm X_2}{\min_{\alpha\ne\beta}|\ell_\alpha-\ell_\beta|}.
\]
For small $\theta>0$ the proof of Lemma~\ref{lem:lip} with $\rho_\pm\succeq\frac a2I$ gives $\Tr(\rho_+-\rho_-)\Delta\ge\frac a{2B^2}\norm{E^*(\rho_+)-E^*(\rho_-)}_2^2\ge\frac{a\kappa^2}{2B^2}\theta^2$. Since $\Delta=O(\theta)$ and $\rho_+-\rho_-=2\theta X+O(\theta^2)$, we get $\Tr X\Delta\ge c_1\theta$. With $\delta_\pm=L_\pm-L_0=O(\theta)$,
\[
\Tr X\Delta=i\Tr\Gamma[L_0,\Delta],\qquad[L_+,L_-]=-[L_0,\Delta]+[\delta_+,\delta_-],
\]
so $|\Tr\Gamma[L_+,L_-]|\ge c_2\theta$ for small $\theta$: the two optimal bets fail to commute at first order.
On the other hand let $z_i^\pm$ be the numbers in Eq.~\eqref{eq:measquad} at $\rho_\pm$, with $a/2$ in place of $a$, and $U_i=L_+-z_i^+I$, $V_i=L_--z_i^-I$. Because $\sum_iM_i=I$,
\[
[L_+,L_-]=\sum_i\big(U_iM_iL_--L_-M_iU_i+z_i^+[M_i,V_i]\big).
\]
With $\Lambda=\max\{|\log\frac a2|,|\log B|\}$ the Cauchy--Schwarz inequality and $\sum_i\Tr M_i=d$ give
\[
|\Tr\Gamma[L_+,L_-]|\le2\norm\Gamma_\infty\Lambda\sqrt d\,\Big[\Big(\sum_i\Tr M_iU_i^2\Big)^{1/2}+\Big(\sum_i\Tr M_iV_i^2\Big)^{1/2}\Big]
\le\frac{8\norm\Gamma_\infty\Lambda\sqrt{Bd}}a\,\big(\ell'_{\rho_+}(M)+\ell'_{\rho_-}(M)\big)^{1/2}.
\]
Hence, for every measurement $M$ and small $\theta$,
\begin{equation}
\ell'_{\rho_+}(M)+\ell'_{\rho_-}(M)\ge c_3\,\theta^2 .
\label{eq:meastwo}
\end{equation}

This is Eq.~\eqref{eq:maintwo}.

\emph{Square-root lower bounds.}
The proof of Proposition~\ref{prop:lower} applies to $\widetilde R_n$, with Eq.~\eqref{eq:measinfo} in place of Eq.~\eqref{eq:infogen} and Eq.~\eqref{eq:meastwo} in place of Lemma~\ref{lem:two}. The constants are uniform if the lower bound on the states, the bounds on $\norm\Gamma_\infty$, on the Lipschitz constant of $L$ and on $M_0$, the constant $\kappa$ and the range of $\theta$ on which the separation holds are uniform. This is the case on the sets $G_j$ in the proof of Lemma~\ref{lem:sqrt}, where the eigenvalue gaps are bounded below, and on the ball in Lemma~\ref{lem:three}, with the fixed generator $\Gamma$. The integration and density arguments are unchanged. This proves the square-root lower bounds in Theorem~\ref{thm:class}(c) and in Corollaries~\ref{cor:simple} and~\ref{cor:sym}, and also for the isotropic states with unknown $P$. The upper bounds hold because wealth satisfies Eq.~\eqref{eq:iidvalid}.

\emph{Logarithmic lower bound.}
Let $K\not\subset S$ be convex and compact with nonempty interior, so that there is $\rho_*$ in the interior of $K$ outside $S$. Put $A=E^*(\rho_*)\ne I$, $\sigma=D\log[A](\rho_*)\in S$ and
\[
A_s=I+s(A-I),\qquad\rho_s=D\exp[\log A_s](\sigma).
\]
Then $\rho_1=\rho_*$, $A_s\in\cE$ for $0<s\le1$, $\Tr\rho_s=\Tr\sigma A_s=1$ and $D\log[A_s](\rho_s)=\sigma$. So on a short interval $J=[s_0,1]$ the $\rho_s$ are states in $K$ with $\rho_s\succeq a_JI$, and $A_s=E^*(\rho_s)$ is optimal both against $S$ and against the common simple null hypothesis $\{\sigma\}$.
Let $s$ be uniformly distributed on $J$, let $\bar P$ be the law of the history under this mixture, $\bar\rho_t=\E[\rho_s\mid H_{t-1}]$, and let $C_t$ be the optimal bet for $\bar\rho_t$ against $\{\sigma\}$. As above, $\E_{\bar P}\log Z_n\le\KL(\bar P\|P_\sigma)$, and by the chain rule the right side is at most $\sum_t\E F_{\bar\rho_t}(C_t)=\sum_t\E F_{\rho_s}(C_t)$. Since $g(\rho_s)=F_{\rho_s}(A_s)$, Lemma~\ref{lem:concave} for $\{\sigma\}$ with $m=\frac12a_J\lambda_{\min}(\sigma)^2$ gives
\[
\E_sR_n^{\pi,Z}(\rho_s)\ge m\sum_{t\le n}\E\norm{A_s-C_t}_2^2\ge m\norm{A-I}_2^2\sum_{t\le n}\E\operatorname{Var}(s\mid H_{t-1}).
\]
The curve is smooth and its states are bounded below, so $\KL(M(\rho_s)\|M(\rho_u))\le C|s-u|^2$ for every measurement. For $h=c\,t^{-1/2}$ with small $c$ the histories of $t-1$ rounds at $s$ and $s+h$ have total variation distance at most $\frac12$, so the sum of the mean squared errors of any estimator of $s$ at these two points is at least $h^2/4$. Integration over $s$, for the posterior mean, gives $\E\operatorname{Var}(s\mid H_{t-1})\ge c'/t$ for large $t$, and summation gives the lower bound of order $\log n$.
For isotropic states with known $P$ the same argument applies with $s=F$, $\sigma=\frac12P+\frac16(I-P)$ and Eq.~\eqref{eq:iso}. Case (a) of Theorem~\ref{thm:class} is attained by $Z_n=1$.\qed

\emph{A line segment with bounded regret.}
Lemma~\ref{lem:loglow} does not extend to all convex compact sets. In dimension four let $S=\{\sigma:\sigma_{11}=\sigma_{22}\}$ and $\rho_s=\frac12\operatorname{diag}(s,1-s,s,1-s)$ for $0.6\le s\le0.8$. By Proposition~\ref{prop:coarse} the optimal bets are $\operatorname{diag}(2s,2(1-s),1,1)$, and the minimax regret of betting strategies is of order $\log n$ by Lemmas~\ref{lem:logup} and~\ref{lem:loglow}.
Now measure in the computational basis, let $N_i$ be the numbers of outcomes, let $\hat s$ be $N_3/(N_3+N_4)$ projected onto $[0.6,0.8]$ ($0.7$ if the denominator vanishes), and put $Z_n=(2\hat s)^{N_1}(2-2\hat s)^{N_2}$. For every fixed $\sigma\in S$, given which rounds have an outcome in $\{1,2\}$ and given all other outcomes, the outcomes in $\{1,2\}$ are independent and fair, so $\E Z_n=1$. For $\rho_s$, with $N_A=N_1+N_2$ and $N_B=N_3+N_4$, the regret is $\E[N_AD(p_s\|p_{\hat s})]$ with $p_s=(s,1-s)$. It is at most $C\,\E[N_A/(N_B+1)]=O(1)$, since $D(p_s\|p_{\hat s})$ is at most a constant times $(\hat s-s)^2$ on this interval, $\E[(\hat s-s)^2\mid N_B]\le C'/(N_B+1)$ uniformly in $s$, and $N_B$ is binomial with parameters $n$ and $\frac12$. The statistic uses later outcomes to choose the odds for earlier rounds, which no betting strategy can do.

\section{Proof of Theorem~\ref{thm:stop}}
\label{app:stop}

Throughout $\rho\succeq aI$ on $K$ and $0<g_0\le g(\rho)\le\log B$ on $K$, which is possible because $K$ is compact and disjoint from the closed set $S$. We use $\ell'_\rho$, $\sigma_\rho$ and $\widetilde R_n$ from Appendix~\ref{app:eprocess} and write $h=h_\alpha$.

\emph{Measurement losses before stopping.}
Let a test have level $\alpha$ and let $\E_\rho\tau<\infty$; otherwise the lower bounds are trivial. Let $P_m,Q_m$ be the laws, for independent copies of $\rho$ and $\sigma_\rho$, of the history up to $\min\{\tau,m\}$, including the decision. The event $\{\tau\le m\}$ has $Q_m$-probability at most $\alpha$ and a $P_m$-probability that tends to one. With $p_m=P_m(\tau\le m)$ the data processing inequality gives $\KL(P_m\|Q_m)\ge p_mh-H_2(p_m)$ with the binary entropy $H_2$. The choices of measurements, the private randomness and the decision to stop have the same conditional laws under $P_m$ and $Q_m$, and $\{\tau\ge t\}$ is determined before round $t$, so by the chain rule $\KL(P_m\|Q_m)=\sum_{t\le m}\E_\rho[1_{\{\tau\ge t\}}\KL(M_t(\rho)\|M_t(\sigma_\rho))]$. The terms are nonnegative, and $m\to\infty$ gives
\begin{equation}
h\le\liminf_{m\to\infty}\KL(P_m\|Q_m)=\E_\rho\sum_{t\le\tau}\big[g(\rho)-\ell'_\rho(M_t)\big],
\qquad\text{so}\qquad g(\rho)\,\E_\rho\tau-h\ge\E_\rho\sum_{t\le\tau}\ell'_\rho(M_t)\ge0 .
\label{eq:stoploss}
\end{equation}
In particular $\E_\rho\tau\ge h/g(\rho)$. If $\rho$ is known, play $E^*(\rho)$ until the wealth reaches $1/\alpha$. The logarithm of the wealth increases by at most $\log B$ in one round, so Wald's identity for $\min\{\tau,m\}$ and $m\to\infty$ give $\E_\rho\tau\le(h+\log B)/g(\rho)$.

\emph{Tests rarely stop early.}
Continue the measurement strategy in an arbitrary way after stopping. One round changes the likelihood ratio of $\rho$ to $\sigma_\rho$ by a factor of at most $B/a$, since $\sigma_\rho\succeq(a/B)I$. With $N=\lfloor h/(2\log(B/a))\rfloor$ a change of measure gives $\Pr_\rho(\tau<N)\le(B/a)^N\alpha\le e^{-h/2}$. As $0\le\ell'_\rho\le\log B$, Eq.~\eqref{eq:stoploss} yields
\[
g(\rho)\,\E_\rho\tau-h\ge\widetilde R_N(\rho)-N\log B\;e^{-h/2}.
\]
The proof of Theorem~\ref{thm:iidevidence} shows that the supremum over $K$ and the average over $K$ of $\widetilde R_N$ are at least $c\sqrt N$ under the assumptions of (i). Since $N$ is of order $h$ and $g\le\log B$, this proves the lower bounds in (i).

\emph{Lower bound in (ii).}
Use the curve $\rho_s$, $s\in J$, the common null state $\sigma$ and the bets $A_s=I+s(A-I)$ and $C_t$ from the logarithmic lower bound in Appendix~\ref{app:eprocess}, with $s$ uniform on $J$, and assume $\sup_K\E_\rho\tau<\infty$. The argument for Eq.~\eqref{eq:stoploss}, applied to the mixture and $\sigma$, gives $h\le\E\sum_{t\le\tau}F_{\bar\rho_t}(C_t)=\E\sum_{t\le\tau}F_{\rho_s}(C_t)$, because $\{\tau\ge t\}$ is determined by $H_{t-1}$; the sums are integrable, since the states $\bar\rho_t$ are bounded below and the bets $C_t$ are therefore uniformly bounded above and away from zero. With Lemma~\ref{lem:concave},
\[
\E_s\big[g(\rho_s)\,\E_{\rho_s}\tau\big]-h\ge\E\sum_{t\le\tau}\big[F_{\rho_s}(A_s)-F_{\rho_s}(C_t)\big]\ge m\norm{A-I}_2^2\;\E\sum_{t\le\tau}\operatorname{Var}(s\mid H_{t-1}).
\]
Replacing $\tau$ by $N$ costs at most $N|J|^2e^{-h/2}$, as above, and $\E\operatorname{Var}(s\mid H_{t-1})\ge c'/t$ for large $t$ and every continued strategy. So the left side is at least of order $\log h$, and $g\le\log B$ gives the claim.

\emph{Upper bounds.}
Use the strategy of Theorem~\ref{thm:upper} in case (i) and that of Lemma~\ref{lem:logup} in case (ii), and let $\tau$ be the first time at which $\log W_t\ge h$. By Eq.~\eqref{eq:super} and Ville's inequality the level is $\alpha$. Let the strategy continue after $\tau$, let $L_t=\ell_\rho(\act_t)$, $T=\min\{\tau,m\}$ and $u=\E_\rho T$. All payoffs are at most $B$, so $\log W_T\le h+\log B$, and
\[
g(\rho)\,u\le h+\log B+\sum_{t\le m}\E_\rho\big[1_{\{T\ge t\}}L_t\big].
\]
In case (i) the exploration rounds $t=k^2$ contribute at most $\log B\;\E_\rho\sqrt T\le\log B\sqrt u$. In the other rounds the fourth moment satisfies $(\E_\rho L_t^4)^{1/4}\le Ct^{-1/2}$: on the good event of Appendix~\ref{app:upper} the loss is at most a constant times the squared error of an estimate based on order $\sqrt t$ independent bounded outcomes, regularized with weight $t^{-1/4}$, whose eighth moment is of order $t^{-2}$, and on the complementary event it is $O(\log t)$ with exponentially small probability in $\sqrt t$. In case (ii) the bound is $Ct^{-1}$ for $t\ge2$, because every round is informative. H\"older's inequality and $\Pr_\rho(T\ge t)\le\min\{1,u/t\}$ give, with $\gamma=\frac12$ in case (i) and $\gamma=1$ in case (ii),
\[
\sum_t\E_\rho\big[1_{\{T\ge t\}}L_t\big]\le C\sum_{t\ge1}t^{-\gamma}\min\{1,(u/t)^{3/4}\}\le
\begin{cases}C'\sqrt u&(\gamma=\frac12),\\C'(1+\log u)&(\gamma=1),\end{cases}
\]
where the sum omits exploration rounds in case (i) and $u\ge1$. Since $g\ge g_0$, first $u\le C''(h+1)$, and inserting this once more bounds $g(\rho)u-h$ by a constant times $\sqrt h$ or $\log h$ for large $h$, uniformly in $m$ and $\rho\in K$. Letting $m\to\infty$ completes the proof.\qed

\section{Proofs of Propositions~\ref{prop:memory} and~\ref{prop:circle}}
\label{app:memory}

\emph{Benchmark.}
For $S=\{I/d\}$ we have $E^*(\rho)=d\rho$ and $g(\rho)=D(\rho\|I/d)$. For a joint measurement of $n$ copies and a statistic that satisfies Eq.~\eqref{eq:iidvalid}, the argument of Appendix~\ref{app:eprocess} and the data processing inequality give $\E_\rho\log Z_n\le D(\rho^{\otimes n}\|(I/d)^{\otimes n})=n\,g(\rho)$.

\emph{Proposition~\ref{prop:memory}(i).}
Let first $n=bm$. A round is a measurement of a system of dimension $d^b$ in the state $\omega(\rho)=\rho^{\otimes b}$, with the null state $I/d^b$, the optimal bet $d^b\omega(\rho)$ and the growth rate $b\,g(\rho)$. The states $\omega(\rho)$, $\rho\in K$, are bounded below, so Theorem~\ref{thm:upper} in dimension $d^b$ gives the upper bound $O(\sqrt m)$.
For $b\ge2$ they form a set with empty interior, so for the lower bound we use a curve, which works for every $b\ge1$. Choose $\rho_0$ in the interior of $K$ with $\rho_0\ne I/d$, a Hermitian $H$ with $[H,\rho_0]\ne0$ and $\rho_\theta=e^{i\theta H}\rho_0e^{-i\theta H}$, which lies in $K$ for small $\theta$. With $H_b=\sum_jI^{\otimes(j-1)}\otimes H\otimes I^{\otimes(b-j)}$ the derivative of $\omega(\rho_\theta)$ at $\theta=0$ is $X_b=i[H_b,\omega(\rho_0)]$. It is not zero, since its partial trace over all but one copy is $i[H,\rho_0]$. It is hidden at $\omega(\rho_0)$, because $d^b\omega(\rho_0)$ is the optimal bet and $PX_bP=0$ for each of its eigenprojections $P$. The optimal bets at $\pm\theta$ differ by $2d^b\theta X_b+O(\theta^2)$. So Proposition~\ref{prop:lower}, in the form of Theorem~\ref{thm:iidevidence}, gives the lower bound of order $\sqrt m$.
If $n$ is not a multiple of $b$, ignoring the last copies changes the regret by at most $b\log d$; for the lower bound, a strategy for $n$ copies is one for the next multiple of $b$ that ignores fewer than $b$ copies.

\emph{Proposition~\ref{prop:memory}(ii).}
There is a state $\sigma_{U,n}$ on $n$ copies, independent of $\rho$, with $D(\rho^{\otimes n}\|\sigma_{U,n})\le\frac{(d+2)(d-1)}2\log(n+1)$ for every $\rho$~\cite{hayashi2009universal}. Measure the eigenprojections of $E_n=d^n\sigma_{U,n}$ and let $Z_n$ be the eigenvalue. For the null state $\E Z_n=\Tr E_n/d^n=1$, and
\[
n\,g(\rho)-\E_\rho\log Z_n=n\log d+\Tr\rho^{\otimes n}\log\rho^{\otimes n}-\Tr\rho^{\otimes n}\log E_n=D(\rho^{\otimes n}\|\sigma_{U,n})=O(\log n).
\]
For the lower bound take a line segment in $K$ of states $\rho_s$ that are diagonal in one fixed basis and depend on $s$ in an affine and nonconstant way. The outcome distribution of any joint measurement on $\rho_s^{\otimes n}$, and on the null state, depends only on its diagonal elements in the product basis. It can therefore be simulated by measuring every copy in this basis and using private randomness, and $Z_n$ becomes a statistic of the simulated history that satisfies Eq.~\eqref{eq:iidvalid}. The optimal bets $d\rho_s$ are affine in $s$ and have the common null state $I/d$, so the logarithmic lower bound of Appendix~\ref{app:eprocess} applies.

\emph{A composite example.}
Let $S=\{\sigma_s=(I+sZ)/2:0\le s\le\frac12\}$ and let $K$ be a closed ball of full-rank qubit states with $\Tr\rho Z<0$. For $\rho\in K$ the bet $2\rho$ is legal, because $\Tr\sigma_s(2\rho)=1+s\Tr\rho Z\le1$. Since $I/2\in S$, it is optimal, and the benchmark is $n\,D(\rho\|I/2)$ for single-copy and for joint measurements, as for the null set $\{I/2\}$. Evidence that is valid for $S$ is valid for $I/2$, so the lower bounds in (i) and (ii) carry over. The upper bound in (i) is Theorem~\ref{thm:upper}. For the upper bound in (ii) choose $\rho_1,\dots,\rho_M\in K$ with $M=O(n^{3/2})$ such that every point of $K$ is within $n^{-1/2}$ of one of them, and measure $E_n=\frac1M\sum_j(2\rho_j)^{\otimes n}$ in its eigenbasis with the eigenvalues as payoffs. Then $\Tr\sigma_s^{\otimes n}E_n\le1$, and by operator monotonicity of the logarithm the regret is at most $\log M+n\min_jD(\rho\|\rho_j)=O(\log n)$.\qed

\emph{Proposition~\ref{prop:circle}(i).}
Let $u_\theta=(\cos\theta,\sin\theta,0)$ and let $\rho_\theta$ have the Bloch vector $ru_\theta$, with $\theta$ uniform on $[0,2\pi)$. By Eq.~\eqref{eq:measreg} it suffices to bound the average $R_t$ over $\theta$ of $\widetilde R_t(\rho_\theta)$, with $R_0=0$.

\emph{One round.}
Write $M_i=w_i(I+v_i\cdot\boldsymbol\sigma)$ with $\sum_iw_i=1$, $\sum_iw_iv_i=0$ and $|v_i|\le1$, and let $x_i=v_i\cdot u_\theta$ and $y_i=v_i\cdot u'_\theta$. Outcome $i$ has probability $w_i(1+rx_i)$ for $\rho_\theta$ and $w_i$ for $I/2$. The function $f(x)=(1+rx)\log(1+rx)$ satisfies $f''\ge r^2/(1+r)$ on $[-1,1]$, and $g(\rho_\theta)=\frac12[f(1)+f(-1)]$. As $\sum_iw_ix_i=0$, comparison of $f$ with its chord gives
\[
\ell'_{\rho_\theta}(M)\ge\lambda\sum_iw_i(1-x_i^2),\qquad\lambda=\frac{r^2}{2(1+r)} .
\]
Since $y_i^2\le1-x_i^2$, the Fisher information about $\theta$ is
\[
I_\theta(M)=\sum_iw_i\frac{r^2y_i^2}{1+rx_i}\le\kappa\,\ell'_{\rho_\theta}(M),\qquad\kappa=\frac{2(1+r)}{1-r} .
\]

\emph{The measurement as an estimate.}
In round $t$, before the outcome is seen, draw an index $i$ with probability $w_i$, let $\phi$ be the azimuth of $v_i$ in the plane of the circle (arbitrary if the projection vanishes) and $\hat\psi=\psi(\phi)$, where $\psi(\theta)=(\cos2\theta,\sin2\theta)$. Then $|\hat\psi-\psi(\theta)|^2=4\sin^2(\phi-\theta)\le4(1-x_i^2)$, so the expected loss of round $t$ is at least $\frac\lambda4\E|\hat\psi-\psi(\theta)|^2$. The angle $2\theta$ is used because the bound on the loss does not distinguish $v_i$ from $-v_i$.
Let $\mathsf S$ be the derivative with respect to $\theta$ of the logarithm of the likelihood of the first $t-1$ rounds. All kernels other than the outcome probabilities are independent of $\theta$, and the scores of the rounds are martingale differences bounded by $r/(1-r)$, which also justifies differentiation under the integral, so $\E\mathsf S^2\le\kappa R_{t-1}$. With $v=\frac12\psi'(\theta)$ we have $v'=-2\psi$, $|v|=|\psi|=1$ and $v\perp\psi$. Integrating the derivative with respect to $\theta$ of $(\hat\psi-\psi(\theta))\cdot v$ times the likelihood over the full circle, where the boundary terms cancel, gives
\[
2=\E\big[(\hat\psi-\psi)\cdot(\mathsf Sv-2\psi)\big]\le\big(\E|\hat\psi-\psi|^2\big)^{1/2}\big(\E\mathsf S^2+4\big)^{1/2}.
\]
Hence $\E|\hat\psi-\psi|^2\ge4/(4+\kappa R_{t-1})$ and $R_t-R_{t-1}\ge\lambda/(4+\kappa R_{t-1})$. So $(4+\kappa R_t)^2$ increases by at least $2\kappa\lambda=2r^2/(1-r)$ in every round, which gives Eq.~\eqref{eq:circle}.

\emph{Proposition~\ref{prop:circle}(ii).}
Write $\kappa_r=r\operatorname{artanh}(r)$. The bet that measures along a unit vector in the plane of the circle and pays $1\pm r$ is legal, and if this vector differs from the direction of the Bloch vector by an angle $\varphi$, the loss is $\kappa_r(1-\cos\varphi)\le\frac12\kappa_r\varphi^2$. All estimates below are uniform in $\theta$.
Fix $0<\varphi\le\frac\pi4$ and $\mu>0$.
\emph{Stage 1:} measure $X$ and $Y$ on $\lceil n^{2/5}\rceil$ copies each, with payoff one, and let $\tilde\theta$ be the direction of the vector of sample means, or zero if both means vanish. (If the first two stages would need more than $n$ copies, which happens only for finitely many $n$, use payoff one throughout.) This costs $O(n^{2/5})$. By Hoeffding's inequality $|\delta|\le n^{-1/10}$ for $\delta=\theta-\tilde\theta$ (modulo $2\pi$), except with a probability of at most $Ce^{-c\,n^{1/5}}$. On the exceptional event the later stages lose at most $2\kappa_rn$, so it contributes $o(1)$.
\emph{Stage 2:} measure $m=\lceil\mu\sqrt n\,\rceil$ copies along the direction $\tilde\theta+\varphi$ and pay $1\pm r$. This costs $m\kappa_r(1-\cos(\varphi-\delta))=m\kappa_r(1-\cos\varphi)+o(\sqrt n)$. The first outcome has probability $\frac12(1+r\cos(\varphi-\delta))$. Let $q$ be the difference of the frequencies of the two outcomes, and let $\hat\delta=\varphi-\arccos(q/r)$, projected onto $[-n^{-1/10},n^{-1/10}]$, with $q/r$ projected onto $[-1,1]$ first. Given the data of the first stage, $q$ has the mean $q_0=r\cos(\varphi-\delta)$, the variance $[1-r^2\cos^2(\varphi-\delta)]/m$ and a fourth central moment $O(m^{-2})$. If $|\delta|\le n^{-1/10}$ and $n$ is large, $q_0$ lies in a fixed compact subinterval of $(-r,r)$. On a slightly larger interval the function $q\mapsto\varphi-\arccos(q/r)$ has a bounded second derivative, and its derivative at $r\cos\varphi$ is $1/(r\sin\varphi)$. The probability that $q$ leaves the larger interval is $O(m^{-2})$, and the error is bounded there. Projection onto $[-n^{-1/10},n^{-1/10}]$ does not increase the error. Thus, uniformly over the data of the first stage with $|\delta|\le n^{-1/10}$,
\[
\E(\hat\delta-\delta)^2\le\frac{1+o(1)}{m\,I(\varphi)},\qquad I(\varphi)=\frac{r^2\sin^2\varphi}{1-r^2\cos^2\varphi}.
\]
\emph{Stage 3:} measure the remaining copies along $\tilde\theta+\hat\delta$ and pay $1\pm r$. This costs at most $\frac12\kappa_rn\,\E(\hat\delta-\delta)^2$ up to the exceptional event.
Altogether
\[
\limsup_{n\to\infty}\sup_\theta\frac{R_n(\rho_\theta)}{\sqrt n}\le\kappa_r\Big[\mu(1-\cos\varphi)+\frac1{2\mu I(\varphi)}\Big],
\]
and the best $\mu$ gives $\kappa_r\big[2(1-\cos\varphi)/I(\varphi)\big]^{1/2}$. As $\varphi\to0$, $(1-\cos\varphi)/I(\varphi)\to(1-r^2)/(2r^2)$, and the bound tends to $(1-r^2)^{1/2}\operatorname{artanh}(r)$. To combine these bounds choose $\varphi_j\downarrow0$ with optimal $\mu_j$ and thresholds $n_j\uparrow\infty$ such that for $n\ge n_j$ the worst-case regret of the $j$th strategy, divided by $\sqrt n$, exceeds its limiting bound by at most $1/j$. Using the $j$th strategy for $n_j\le n<n_{j+1}$ gives the claim.\qed

\section{Simulated strategies: details and constants}
\label{app:num}

\emph{Specification and recorded run.}
The strategies, the leading-order predictions and the acceptance criteria were specified before the recorded run. Smaller trial runs preceded it; after one of them a descriptive grid of shorter horizons was added, and the criteria were not changed. Because the simulations share one sequence of random seeds, this addition changed the seeds of the simulations of false rejections. The time stamps of the specification are local and were not registered with a third party.
Because the strategies for an unknown direction ignore the outcomes of exploitation rounds, their bet is constant between explorations, and horizons of $10^8$ rounds can be evaluated exactly in blocks.
First-order (delta-method) estimates of the standard error of the exponents in Table~\ref{tab:const} are at most \nExpErr{} if the covariance between the two horizons, which use the same trajectories, is ignored.
The summaries of the evidence that remains were computed after the run.

\emph{Exploration times.}
Exploration takes place in rounds $t_k=\max\{\lceil(k/c)^2\rceil,t_{k-1}+1\}$ with $t_0=0$. For an unknown Bloch vector, sample means of axes not yet measured are zero, and the strategy uses payoff one before the first exploration.

\emph{Choice of the projector.}
For isotropic states the products of Pauli operators are measured in the order $XX,XY,XZ,YX,\dots,ZZ$, repeated cyclically, and all payoffs are one until nine explorations have been completed. Thereafter the correlation matrix of the projector is the orthogonal matrix of determinant $-1$ closest in Frobenius norm to the matrix $\hat T$ of sample means: if $\hat T=U\Sigma V^T$ with decreasing singular values, it is $U\operatorname{diag}(1,1,-\det(UV^T))V^T$.
The closest matrix is not unique if a sign has to be flipped and the two smallest singular values coincide, or if $\hat T$ has rank at most one; we then use the singular vectors returned by NumPy's \texttt{linalg.svd} (version 2.4.6 in the recorded run).
Since the closest matrix is unique near the true correlation matrix, the probability of this event decreases exponentially with the number of explorations. The choice therefore changes the expected cumulative regret by at most $O(1)$ and leaves Eq.~\eqref{eq:KE} unchanged.

\begin{figure}[t]
\centering
\includegraphics{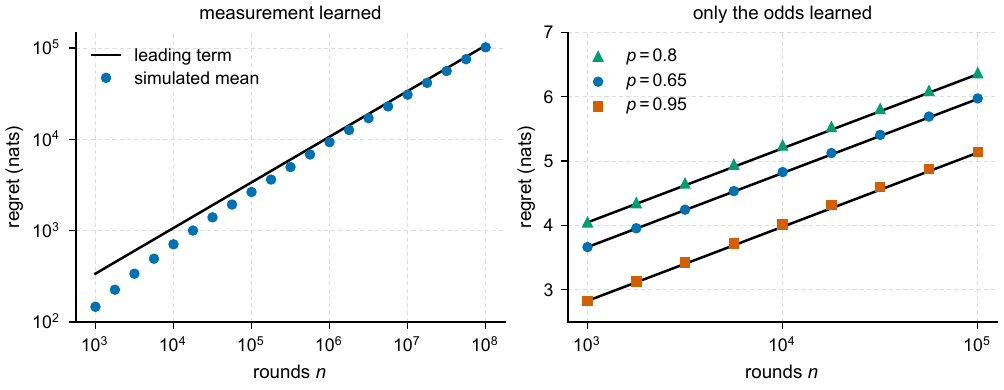}
\caption{Mean cumulative loss over \nTraj{} trajectories. Left: unknown Bloch vector $(0,0,0.6)$, $c=1$, on logarithmic axes, with the leading term of Eq.~\eqref{eq:KD}. Right: known measurement with unknown success probability $p$; the lines are $\bar R_{n_0}+\frac12\ln(n/n_0)$ with $n_0=10^3$.}
\label{fig:rates}
\end{figure}

\emph{Known measurement.}
In round $t\ge2$ the strategy sets $q_t$ equal to the past frequency of successes clipped to $[0.55,0.98]$ and pays $2q_t$ on success and $2(1-q_t)$ on failure; the payoff in the first round is one.
Clipping is essential: with an unclipped frequency of one a single failure would lose the entire wealth, and the expected loss would be infinite.
A least-squares fit of the regret against $\ln n$ over $10^3\le n\le10^5$ gives slopes \nLogSlopeSixFive, \nLogSlopeEight{} and \nLogSlopeNineFive{} for $p=0.65$, $0.8$ and $0.95$ (specified: $0.50\pm0.06$; Fig.~\ref{fig:rates}).

\emph{Remaining evidence at $F=0.9$.}
For $c=1$ the ratio of the mean regrets of the strategies for unknown and known entanglement direction is about \nDirRatioThousand{} at $10^3$ copies and \nDirRatioHundredThousand{} at $10^5$; an independent set of trajectories with the same parameters, from the main grid, gives \nDirRatioThousandMain{} and \nDirRatioHundredThousandMain. The two tasks differ in prior information, so these ratios compare two strategies and are not a universal penalty.
At $10^3$ copies the two independent sets give the expected log-wealth $\nNetOne\pm\nNetErr$ and $\nNetOneMain\pm\nNetErrMain$ nats (one standard error) for $c=1$; the enumeration quoted in Sec.~\ref{sec:num} uses the same convention for nonunique singular vectors.
For the optimal bet with known state the standard deviation of $\log W_n$ is $\ln\frac F{1-F}\sqrt{F(1-F)n}$, about $\nFluct\sqrt n$. The leading term of the regret for $c=c_*$ is $\nLeadBest\sqrt n$, about \nLeadSd{} times as large.
Minimized over $c$, the leading term is $2\sqrt{gkn}$, where $k$ is $K_D$ or $27\ln\frac F{1-F}/(4w)$, and it equals $n\,g$ at $n=4k/g$; this gives the scales in Sec.~\ref{sec:num}. For $F=0.9$ and $c=c_*$ the estimated expected log-wealth in the recorded run is already positive at $n=56$.

\emph{False rejection.}
In \nAlarmTraj{} runs of \nAlarmRounds{} rounds, the wealth reached $1/\alpha$ in \nAlarmMixedFive{} runs for $\alpha=0.05$ and in \nAlarmMixedOne{} for $\alpha=0.01$ when the source was maximally mixed, and in \nAlarmSepFive{} and \nAlarmSepOne{} runs for a source that emits in each round a product state most favourable to the current bet. The specified limit was $\alpha N+3\sqrt{\alpha(1-\alpha)N}$ for $N$ runs.
The first test uses the strategy for an unknown Bloch vector, the second the wealth law of the strategy for an unknown entanglement direction at $F=0.9$, both with $c=1$.
In the second test the payoffs on betting rounds are $1.8$ and $0.2$ with equal probability whatever direction has been learned, because every maximally entangled projector has overlap $1/2$ with some product state; we simulate this law directly, so the test does not exercise the direction estimator.

\emph{Expansions.}
All expansions are for a fixed state and fixed $c>0$, as $n\to\infty$. There are $c\sqrt n+O(1)$ explorations up to round $n$. Between explorations $k$ and $k+1$ there are $2k/c^2+O(1)$ exploitation rounds, so a loss $\frac{K}{2N}+\frac{A}{N^{3/2}}+O(N^{-2})$ after $N$ explorations contributes $\frac Kc\sqrt n+\frac{4A}{c^{3/2}}n^{1/4}+O(\log n)$, and the explorations themselves cost $g\,c\sqrt n+O(1)$. The last, possibly incomplete block contributes $O(1)$.

\emph{Unknown Bloch vector.}
For $S=\{I/2\}$ the bet $I+\mathbf b\cdot\boldsymbol\sigma$ has growth $\frac12\ln(1-b^2)+\frac{\operatorname{artanh}b}b\,\mathbf r\cdot\mathbf b$, which is maximal at $\mathbf b=\mathbf r$. Let $\phi(\mathbf r)=g(\rho)$. The loss is the Bregman divergence $\phi(\mathbf r)-\phi(\mathbf b)-\nabla\phi(\mathbf b)\cdot(\mathbf r-\mathbf b)$, so with $\boldsymbol\delta=\mathbf b-\mathbf r$
\[
\ell=\tfrac12D^2\phi[\boldsymbol\delta,\boldsymbol\delta]+\tfrac13D^3\phi[\boldsymbol\delta,\boldsymbol\delta,\boldsymbol\delta]+O(|\boldsymbol\delta|^4),\qquad
D^2\phi=H=h_{\rm t}I+(h_{\rm r}-h_{\rm t})\mathbf u\mathbf u^T,
\]
where $\mathbf u=\mathbf r/r$, $h_{\rm r}=1/(1-r^2)$ and $h_{\rm t}=\operatorname{artanh}(r)/r$.
After $N$ explorations axis $j$ has been measured $N/3+O(1)$ times, so its sample mean has variance $3(1-r_j^2)/N+O(N^{-2})$; its third central and fourth central moments are $O(N^{-2})$, and for $r<1$ the projection onto the unit ball acts with exponentially small probability. With shrinkage,
$\boldsymbol\delta=(1-N^{-1/2})\boldsymbol\epsilon-N^{-1/2}\mathbf r$ up to this event, where $\boldsymbol\epsilon$ has covariance $V/N+O(N^{-2})$ with $V=3\operatorname{diag}(1-r_j^2)$. Outside a fixed neighbourhood of $\mathbf r$, shrinkage bounds the loss by $O(\log N)$ while the probability decays exponentially in $N$, so this event is negligible at every polynomial order. The second-order term gives $K_D=\Tr HV+\mathbf r^TH\mathbf r$, that is
\[
K_D=3\sum_jH_{jj}(1-r_j^2)+h_{\rm r}r^2 .
\]
At order $N^{-3/2}$ the shrinkage of the noise contributes $-\Tr HV$, and the cubic term contributes $-\frac13\big(3D^3\phi[\mathbf r,\cdot,\cdot]\!:\!V+D^3\phi[\mathbf r,\mathbf r,\mathbf r]\big)$. With $D^3\phi[\mathbf r,\cdot,\cdot]=r\,\partial_rh_{\rm r}\,\mathbf u\mathbf u^T+(h_{\rm r}-h_{\rm t})(I-\mathbf u\mathbf u^T)$ and $r\,\partial_rh_{\rm r}=2r^2h_{\rm r}^2$ this sums to
\[
A=-h_{\rm r}\Tr V-2r^2h_{\rm r}^2\Big(\mathbf u^TV\mathbf u+\frac{r^2}3\Big)<0 .
\]
As $r\uparrow1$, $K_D=\Theta((1-r)^{-1})$ and $-A=\Theta((1-r)^{-2})$. At fixed $c$ the size of the second term relative to the first therefore scales as $(1-r)^{-1}n^{-1/4}$, and the expansion is not uniform near the pure-state boundary.

\emph{Unknown entanglement direction.}
Let $J=\operatorname{diag}(1,-1,1)$ be the correlation matrix of $P$ and $w=(4F-1)/3$, so that the state has correlation matrix $wJ$. The strategy takes the orthogonal matrix $\hat J$ of determinant $-1$ nearest to the estimate $\hat T=wJ+\Delta$. The loss of the corresponding bet is $w\ln\frac F{1-F}\,(1-\Tr P\hat P)$ with $\Tr P\hat P=\frac14(1+\Tr J^T\hat J)$. Near $wJ$ the map $\hat T\mapsto\hat J$ is smooth and $J^T\hat J=I+\frac1w\operatorname{skew}(J^T\Delta)+O(\norm\Delta^2)$ with $\operatorname{skew}(M)=(M-M^T)/2$; the probability of leaving this neighbourhood is exponentially small. The nine settings use disjoint sets of copies, so the entries of $\Delta$ are independent, with third central and fourth central moments of order $N^{-2}$. The off-diagonal entries have mean zero and variance $9/N+O(N^{-2})$, so each of the three rotation coordinates has variance $9/(2w^2N)+O(N^{-2})$. Since $1-\Tr P\hat P=\theta^2/4+O(\theta^4)$ for total rotation angle $\theta$, the expected loss is $\frac{27\ln[F/(1-F)]}{8wN}+O(N^{-2})$. This gives Eq.~\eqref{eq:KE}.

\emph{Known direction.}
Let $p\in(0.55,0.98)$ be fixed, $m=t-1\ge1$, $\bar p_m$ the frequency of successes and $q_t$ its clipped value. Choose $\eta>0$ with $[p-\eta,p+\eta]\subset(0.55,0.98)$. If $|\bar p_m-p|\le\eta$, clipping is inactive and the binary relative entropy has a third-order Taylor expansion with bounded fourth-order remainder. On the complementary event, whose probability is exponentially small in $m$, the loss after clipping is bounded. (Without clipping the expected loss would be infinite for every $m$.) The binomial central moments then give an expected loss $\frac1{2m}+O(m^{-2})$ in round $t$, and, including the bounded loss of the first round, regret $\frac12\ln n+O(1)$.

\end{document}